\documentclass[conference,10pt, a4]{IEEEtran}
\IEEEoverridecommandlockouts
\usepackage{amsmath,amssymb,amsfonts}
\usepackage{graphicx}
\usepackage{textcomp}
\usepackage{xcolor}
\usepackage{todonotes}            % for submission: \usepackage[disable]{todonotes}
\usepackage{booktabs}
\usepackage{multirow}
\usepackage{siunitx}
\usepackage{bm}
\usepackage{algorithmic}
\usepackage{nicefrac}
\usepackage[normalem]{ulem}       % normalem: keeps \emph italic instead of underlined

\usepackage{tikz}
\usetikzlibrary{arrows.meta,fit,backgrounds,calc,patterns.meta,spy,positioning,shapes.multipart,shapes.geometric,shapes.misc} % shapes.misc: gate-blind cross in Fig. 3
\usepackage{pgfplots}
\usepgfplotslibrary{groupplots}
\pgfplotsset{compat=1.18,
  every axis/.append style={
    tick label style={font=\footnotesize},
    label style={font=\footnotesize},
    title style={font=\footnotesize},
    legend style={font=\scriptsize, cells={anchor=west}},
  },
  wcncplot/.style={
    axis lines=box,
    scale only axis,
    width=\figurewidth,
    height=\figureheight,
    grid=both,
    major grid style={solid, gray!55, line width=0.5pt},
    minor grid style={solid, gray!40, line width=0.4pt},
    log ticks with fixed point,
    xlabel style={font=\footnotesize},
    ylabel style={font=\footnotesize},
    tick label style={font=\footnotesize},
  },
}
\newlength\figureheight
\newlength\figurewidth
\usepackage[acronym,shortcuts,nonumberlist,nopostdot]{glossaries}
\makeglossaries
\setglossarystyle{long}
\newacronym{ue}{UE}{user equipment}
\newacronym{gnb}{gNB}{next-generation Node B}
\newacronym{ru}{RU}{radio unit}
\newacronym{usrp}{USRP}{universal software radio peripheral}
\newacronym{nr}{NR}{New Radio}
\newacronym{fr1}{FR1}{frequency range 1}
\newacronym{ul}{UL}{uplink}
\newacronym{srs}{SRS}{sounding reference signal}
\newacronym{pusch}{PUSCH}{physical uplink shared channel}
\newacronym{dmrs}{DMRS}{demodulation reference signal}
\newacronym{ofdm}{OFDM}{orthogonal frequency-division multiplexing}
\newacronym{idft}{IDFT}{inverse discrete Fourier transform}
\newacronym{rf}{RF}{radio frequency}
\newacronym{snr}{SNR}{signal-to-noise ratio}
\newacronym{awgn}{AWGN}{additive white Gaussian noise}
\newacronym{los}{LoS}{line-of-sight}
\newacronym{nlos}{NLoS}{non-line-of-sight}
\newacronym{aoa}{AoA}{angle of arrival}
\newacronym{doa}{DoA}{direction of arrival}
\newacronym{ula}{ULA}{uniform linear array}
\newacronym{coa}{COA}{coprime array}
\newacronym{mimo}{MIMO}{multiple-input multiple-output}
\newacronym{mra}{MRA}{minimum-redundancy array}
\newacronym{bl}{BL}{Bartlett beamforming}
\newacronym{fapbl}{FAPBL}{first-arrival-path Bartlett beamforming}
\newacronym{music}{MUSIC}{multiple signal classification}
\newacronym{mae}{MAE}{mean absolute error}
\newacronym{rmse}{RMSE}{root-mean-square error}
\newacronym{P90}{P90}{90th percentile}
\newacronym{cdf}{CDF}{cumulative distribution function}
\newacronym{ccdf}{CCDF}{complementary cumulative distribution function}
\newacronym{cfr}{CFR}{channel frequency response}

\usepackage[style=ieee, sorting=none, isbn=false, doi=false, url=false, eprint=false, maxbibnames=3, minbibnames=1]{biblatex} % biblatex loads url, so \url in the intro footnote works
\AtBeginBibliography{\footnotesize}
\AtEveryBibitem{\ifentrytype{report}{\clearlist{institution}}{}}% standards: the author (3GPP, O-RAN Alliance, ITU-R) is the issuer, so it is not printed twice

\begin{document}

\title{Four-Element Sparse Arrays for Indoor 5G NR AoA Estimation}

\author{
\IEEEauthorblockN{Leon Horn\mbox{$^{1}$}, Roya Khanzadeh\mbox{$^{1,2}$}, Tim B. Johansson\mbox{$^{1,3}$}, Andreas Springer\mbox{$^{1,2}$}}\\
\IEEEauthorblockA{\mbox{$^{1}$}Johannes Kepler University Linz, Institute for Communications Engineering and RF-Systems, Linz, Austria, \\
\mbox{$^{2}$}JKU LIT SAL IWS Lab, Linz, Austria,
 \mbox{$^{3}$}Silicon Austria Labs GmbH, Linz, Austria\\
 \{leon.horn,  roya.khanzadeh, andreas.springer\}@jku.at, tim.johansson@silicon-austria.com
        }
%%\thanks{\copyright 2026 IEEE. Personal use of this material is permitted.  Permission from IEEE must be obtained for all other uses, in any current or future media, including reprinting/republishing this material for advertising or promotional purposes, creating new collective works, for resale or redistribution to servers or lists, or reuse of any copyrighted component of this work in other works.}
}

\maketitle
\begin{abstract}
Uplink \gls{aoa} estimation enables 5G \gls{nr} indoor positioning without synchronization between sites, but the four receive chains of typical indoor radio units limit the antenna array aperture and thus the angle resolution.
Sparse arrays enlarge the aperture at the same hardware cost, but are more sensitive to strong multipath, which can be partly removed by isolating the \gls{los} path in the time domain.
We compare a four-antenna \gls{ula}, coprime array, and \gls{mra} with a seven-antenna \gls{ula} of the same aperture as the \gls{mra} on standard-compliant 5G \gls{nr} sounding reference signal channel estimates in three ray-traced indoor environments, using \gls{bl} with and without first selecting the \gls{los} bin, which we call \gls{fapbl}.
With \gls{bl}, the \gls{mra} halves the median error of the four-antenna \gls{ula}, approaching the seven-antenna \gls{ula}, while neither sparse array significantly alters the share of errors greater than \ang{15}.
\Gls{fapbl} reduces the number of these errors for every antenna layout if the strongest non-line-of-sight path can be separated in time from the \gls{los} path. This means that paths within the \gls{los} bin remain its main error source.
In a two-site localization example, the median/90th-percentile localization error of the four-antenna \gls{ula} with \gls{bl}, \qty{1.36}{\metre}/\qty{11.1}{\metre}, drops to \qty{0.65}{\metre}/\qty{4.38}{\metre} by selecting the \gls{los} bin and to \qty{0.36}{\metre}/\qty{2.44}{\metre} with the larger aperture of the \gls{mra}, without additional antenna elements or receive chains.

\end{abstract}
% Reset so the body re-introduces acronyms (abstract is self-contained).
\glsresetall

% IEEEtran \include issues \clearpage (wastes a page per chapter). Use \input.
% !TEX root = <main.tex>
% Rewritten 2026-10-18 from the author's blue draft of 2026-10-11 (Overleaf c636226) along the agreed red line (docs/11)
% and terminology (docs/13). One step of the red line per paragraph. Version 3 after the author's second review.
\section{Introduction}
\label{sec:intro}
%==============================================================================

Many applications of private 5G networks in industrial automation benefit from knowing the position of their devices. 5G \gls{nr} supports several localization concepts for the \gls{ue}, among them time-based methods like time-difference of arrival as well as angle-based methods like uplink \gls{aoa}~\cite{5g_pos_tutorial}. \gls{aoa} is more readily accessible, since it needs phase coherence only within one \gls{ru}, whereas time-difference of arrival requires nanosecond synchronization between the \glspl{gnb}~\cite{oai_ultdoa}.
Besides hardware impairments and multipath, the accuracy of \gls{aoa} estimation is limited by the angular resolution, which improves with the aperture of the antenna array. However, commercially available indoor \glspl{ru} as well as software-defined radios often have only four receive chains~\cite{oran_ipc_hrd,picocell_doa}, which limits the aperture of a \gls{ula}.

Sparse layouts enlarge the aperture without increasing hardware effort: on a half-wavelength grid, four antennas span an aperture of \mbox{$1.5\lambda$} as a \gls{ula}, \mbox{$2\lambda$} as a \gls{coa}~\cite{vaidyanathan_coprime}, and \mbox{$3\lambda$} as a \gls{mra}~\cite{moffet_mra}, which matches the aperture of a seven-antenna \gls{ula}. However, spacing the antennas out also makes the layout less robust to strong coherent multipath~\cite{vaidyanathan_fund}.  
Whereas the antenna array layout influences how well paths can be separated by their angle, the bandwidth $B$ influences how well they can be separated in the time domain, since paths whose delays differ by more than \mbox{$1/B$} fall into different bins of the discrete-time channel impulse response.
Before estimating the \gls{aoa} from the signal, selecting the bin of the first-arriving path (the \gls{los} bin) removes paths outside this bin. This is an established method in \gls{aoa} estimation from \gls{ofdm} signals~\cite{Inserra2013,picocell_doa}.
Paths that arrive within \mbox{$1/B$} of the \gls{los} path, which we call in-bin paths, fall into the same bin and are correlated with the \gls{los} path. Sparse arrays are more susceptible to errors introduced by those paths.
 
\citeauthor{ceresoli_aoa}~\cite{ceresoli_aoa} showed on an open-source testbed with a four-antenna \gls{ula} that \gls{aoa} estimation with, e.g., \gls{music} has errors below \ang{2} in over \qty{95}{\percent} of the cases without multipath, and that multipath is the main source of larger errors.
\citeauthor{single_anchor_aoa}~\cite{single_anchor_aoa} also use \gls{music} for \gls{aoa} estimation and show that the performance degradation with increasing link distance can be reduced with joint angle and delay estimation.
\citeauthor{picocell_doa}~\cite{picocell_doa} resolved the paths in the time domain before estimating the \gls{aoa} and, together with array calibration, achieved reliable 2-D localization with two \glspl{gnb} in most cases.
\citeauthor{averin_redcap}~\cite{averin_redcap} simulated uplink \gls{aoa} localization in a 3GPP indoor factory setting with 18 sites and reported a horizontal error of \qty{0.32}{\metre} in \qty{90}{\percent} of the cases with \mbox{$8\times8$} antennas per site, which increased to \qty{1.27}{\metre} with \mbox{$4\times4$} antennas.
\citeauthor{min_sparse_mimo}~\cite{min_sparse_mimo} proposed sparse nested and coprime array layouts at the base station to localize more uncorrelated \glspl{ue} than antennas, but not for a single \gls{ue} under multipath.
Together, these works suggest that a larger aperture lowers the estimation error and that isolating the \gls{los} path in the time domain reduces the effect of multipath. However, to the best of our knowledge, \gls{aoa} estimation using sparse antenna arrays in 5G \gls{fr1} indoor environments has not been studied in the literature, despite its various applications.

We fill this gap by analyzing the use of three antenna layouts, \gls{ula}-4, \gls{coa}-4, and \gls{mra}-4, for \gls{aoa} estimation and comparing them to a \gls{ula}-7, which has the same aperture as \gls{mra}-4. We use standard-compliant 5G \gls{nr} uplink signals: the \gls{gnb} estimates the channel response from the uplink \gls{srs} after it has passed through a ray-traced multipath channel, for every antenna layout.
We estimate the \gls{aoa} with \gls{bl}, both directly and after selecting the \gls{los} bin in the time domain, which we call \gls{fapbl}.
To compare the layouts under similar channel conditions across environments, we split the links into four regimes by whether the \gls{los} path dominates, indicated by the Ricean \mbox{$K$}-factor and by whether the strongest \gls{nlos} path is an in-bin path, since \gls{fapbl} can remove it only if it is not.
\begin{enumerate}
  \item We analyze the \gls{aoa} error in a 5G \gls{nr} communication setup and show that a sparse four-antenna \gls{mra} with \gls{fapbl}, which selects the \gls{los} bin in the time domain, almost reaches the median and 90th percentile \gls{aoa} error of a seven-antenna \gls{ula} when the \gls{los} path dominates.
  \item We extend the analysis by introducing the four different propagation regimes and compare \gls{bl} and \gls{fapbl} with all antenna layouts. The results show that the isolation of the time-domain \gls{los} bin reduces the errors larger than \ang{15} by \qtyrange{75}{84}{\percent} if the strongest \gls{nlos} path lies outside the \gls{los} bin. 
  \item We translate the \gls{aoa} gains into 2-D localization accuracy with two \glspl{gnb} in one environment and show that the median/90th-percentile position error of the four-antenna \gls{ula} with \gls{bl}, \qty{1.36}{\metre}/\qty{11.1}{\metre}, drops to \qty{0.65}{\metre}/\qty{4.38}{\metre} by selecting the \gls{los} bin and to \qty{0.36}{\metre}/\qty{2.44}{\metre} with the larger aperture of the \gls{mra}, without additional antenna elements or receive chains.

\end{enumerate}

% !TEX root = <main.tex>
% Rewritten 2026-10-18 along the signal path (author's review): A what is sent and received, B array layouts and the
% angle dependence, C the ray-traced paths that form the channel, their delays and the LoS bin. No semicolons.
\section{System Model}
\label{sec:system}
\label{sec:theory} % kept so existing \ref{sec:theory} calls still resolve
\begin{figure}[!t]
  \centering
  % MUSIC removed (author, 2026-10-24): BL and FAPBL only, two wider boxes.
% Fig. 1 (author, 2026-10-21): compact three-row version (variant 3 of build/new_results/fig1_compact), all text in
% \scriptsize, evaluation in one line, bold symbols as in the text, estimator boxes show only their input matrix.
\definecolor{chainblue}{RGB}{0,114,189}%
\colorlet{chainfill}{chainblue!14}% header fill; black!10 gives a grey-only version
\begin{tikzpicture}[
  font=\scriptsize,
  x=1mm, y=1mm,
  box/.style={draw=black!80, line width=0.55pt, inner xsep=0.8mm, outer sep=0pt, align=center},
  blk/.style={box,
    rectangle split, rectangle split parts=2,
    rectangle split part fill={chainfill, white}, inner ysep=0.6pt},
  hdr/.style={blk, text width=17.4mm},
  est/.style={blk, text width=40.4mm},
  ev/.style={box, fill=black!10, text width=86.4mm, inner ysep=0.8pt},
  lbl/.style={anchor=south west, inner sep=0pt},
  arr/.style={-{Stealth[length=1.3mm]}, line width=0.6pt, draw=black!80},
  ln/.style={line width=0.6pt, draw=black!80}
]
% struts: equal header height, equal first-line height and last-line depth in every body (local to the picture)
\def\fcHs{\rule[-0.5mm]{0pt}{2.15mm}}%
\def\fcBs{\strut}%
\def\fcOne#1{\parbox[c][2\baselineskip][c]{\linewidth}{\centering#1}}% one-line body, same height as two lines
\node[lbl] at (0,0.8) {System model, Sec.~\ref{sec:system}};
\node[hdr, anchor=north] (x) at (9.5,0)  {\fcHs SRS\nodepart{two}\fcBs 2 \gls{ue} antennas\\pilots \mbox{$\mathbf{X}$}\fcBs};
\node[hdr, anchor=north] (p) at (32.5,0) {\fcHs ray tracer\nodepart{two}\fcBs each \gls{ue} and\\\gls{gnb} antenna\fcBs};
\node[hdr, anchor=north] (y) at (55.5,0) {\fcHs channel\nodepart{two}\fcBs AWGN\\\mbox{$\mathbf{Y}{=}\mathbf{H}\mathbf{X}{+}\mathbf{W}$}\fcBs};
\node[hdr, anchor=north] (h) at (78.5,0) {\fcHs LS estimate\nodepart{two}\fcOne{\mbox{$\widehat{\mathbf{H}}$}}};
\draw[arr] (x) -- (p);
\draw[arr] (p) -- (y);
\draw[arr] (y) -- (h);

% bus band: row label above the bus line
\path (h.south) ++(0,-4.2) coordinate (bus);
\node[lbl] at (0,0 |- bus) [yshift=0.8mm] {Estimators, Sec.~\ref{sec:method}};
\node[est, anchor=north] (bl) at ([yshift=-2.5mm]22,0 |- bus) {\fcHs BL, Sec.~\ref{sec:bartlett}\nodepart{two}\fcBs\mbox{$\mathbf{R}$\,/\,$\mathbf{R}_v$}\fcBs};
\node[est, anchor=north] (fp) at ([yshift=-2.5mm]66,0 |- bus)   {\fcHs FAPBL, Sec.~\ref{sec:tdlos}\nodepart{two}\fcBs\mbox{$\mathbf{R}_m$}\fcBs};
\draw[ln] (h.south) -- (bus);
\draw[ln] (bus) -- (22,0 |- bus);
\draw[arr] (22,0 |- bus) -- (bl.north);
\draw[arr] (66,0 |- bus) -- (fp.north);

\node[ev, anchor=north] (evn) at ([yshift=-2.4mm]44,0 |- bl.south) {\fcBs evaluation: \mbox{$|e|$} per regime (Sec.~\ref{sec:results-n4}), two-site 2-D position estimate (Sec.~\ref{sec:loc})\fcBs};
\draw[arr] (bl) -- (bl |- evn.north);
\draw[arr] (fp) -- (fp |- evn.north);
\end{tikzpicture}%
  \caption{Evaluation pipeline: one channel estimate per antenna layout for the same links (top row) and the applied \gls{aoa} estimators (below).}
  \label{fig:signal}
\end{figure}
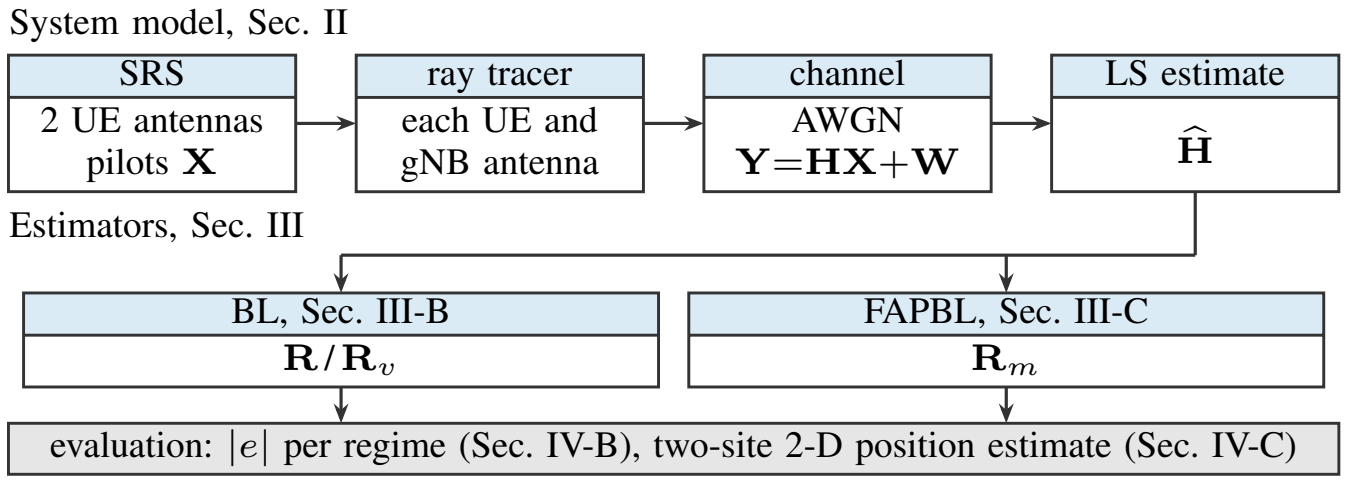

%==============================================================================
Fig.~\ref{fig:signal} gives an overview of the simulated system.
A \gls{ue} with two antennas transmits a standard-compliant 5G~\gls{nr} \gls{srs}~\cite{ts38211} (Sec.~\ref{sec:srs}).
A ray tracer computes the channel between each \gls{ue} antenna and each antenna of the \gls{gnb} array (Secs.~\ref{sec:layouts} and~\ref{sec:channel}), and the \gls{gnb} receives the \gls{srs} with \gls{awgn} and computes the least-squares channel estimate \mbox{$\widehat{\mathbf{H}}$} (Sec.~\ref{sec:srs}).
For each layout, this estimate is the input to both \gls{aoa} estimators described in Sec.~\ref{sec:method}, and Sec.~\ref{sec:results} evaluates their errors per regime and in a two-site localization example.

%------------------------------------------------------------------------------
\subsection{Simulated \glsentrytext{srs} Link and Channel Estimate}
\label{sec:srs}
We simulate the transmission of one uplink \gls{srs} symbol~\cite{ts38211} from \gls{ue} to \gls{gnb}.
The \gls{srs} is a known reference signal that can be used for localization~\cite{5g_pos_tutorial}. Each of the \mbox{$N_\mathrm{tx}=2$} \gls{ue} antennas sends it on the same subset of subcarriers with a different cyclic shift. The \mbox{$K_\mathrm{sc}$} subcarriers are spaced
 \mbox{$\Delta f$} apart and span the bandwidth \mbox{$B\approx K_\mathrm{sc}\Delta f$}.
The \gls{ue} antennas and the \mbox{$N$}~\gls{gnb} antennas form a \gls{mimo} channel, which we obtain by ray tracing in a 3-D model of the environment (Sec.~\ref{sec:channel}).
At \gls{gnb} antenna \mbox{$i$}, the pilot \mbox{$X_{k,t}$} of \gls{ue} antenna \mbox{$t$} on subcarrier \mbox{$k$} arrives as
\begin{equation}
  Y_{i,k,t} = H_{i,k,t}\,X_{k,t} + W_{i,k,t},
  \label{eq:rx}
\end{equation}
with channel frequency response \mbox{$H_{i,k,t}$} and \gls{awgn} \mbox{$W_{i,k,t}$}.
The \gls{gnb} separates the \gls{ue} antennas by their cyclic shifts, computes the least-squares estimate
 \mbox{$\widehat{H}_{i,k,t}=Y_{i,k,t}/X_{k,t}$} on the pilot subcarriers and interpolates it between the pilots as implemented in the MATLAB 5G Toolbox~\cite{matlab_5g}.
The estimates of all \mbox{$N$} \gls{gnb} antennas, \mbox{$K_\mathrm{sc}$} subcarriers, and \mbox{$N_\mathrm{tx}$} \gls{ue} antennas form the tensor \mbox{$\widehat{\mathbf{H}}\in\mathbb{C}^{N\times K_\mathrm{sc}\times N_\mathrm{tx}}$}, the common input to every estimator.

%------------------------------------------------------------------------------
\subsection{Array Layouts}
\label{sec:layouts}
The \gls{gnb} has a horizontal linear array of \mbox{$N$} patch antennas at integer positions \mbox{$\mathcal{N}=\{n_1,\ldots,n_N\}$} on a grid of spacing \mbox{$d=\lambda/2$}.
We compare three layouts with \mbox{$N=4$} receive chains, a \gls{ula} (\mbox{$\{0,1,2,3\}$}), a \gls{coa}~\cite{vaidyanathan_coprime} (\mbox{$\{0,2,3,4\}$}), and an \gls{mra}~\cite{moffet_mra} (\mbox{$\{0,1,4,6\}$}), with apertures \mbox{$(n_N-n_1)d$} of \mbox{$1.5\lambda$}, \mbox{$2\lambda$}, and \mbox{$3\lambda$}, respectively. At \qty{3.45}{\giga\hertz}, the sparse layouts thus need a wider array, up to \qty{26}{\centi\metre} instead of \qty{13}{\centi\metre}, but no further receive chains.
\gls{ula}-7 (\mbox{$\{0,\ldots,6\}$}) spans the aperture of the \gls{mra} and serves as a same-aperture reference. All layouts share the same centroid.
A linear array measures only the cone angle \mbox{$\theta$} of an arriving path, which combines its azimuth \mbox{$\phi$} and elevation \mbox{$\varepsilon$} as \mbox{$\sin\theta=\cos\varepsilon\sin\phi$}. We use $\theta$ throughout this work and compare it to the ground truth $\theta_\mathrm{LoS}$.
The array response to a plane wave from cone angle \mbox{$\theta$} is the steering vector
\begin{equation}
  \mathbf{a}(\theta)=\bigl[e^{\,j\pi n_1\sin\theta},\ldots,e^{\,j\pi n_N\sin\theta}\bigr]^\mathrm{T}.
  \label{eq:steer}
\end{equation}

%------------------------------------------------------------------------------
\subsection{Ray-Traced Channel and the \glsentrytext{los} Bin}
\label{sec:channel}
\label{sec:delay}
The ray tracer (Sec.~\ref{sec:setup}) launches rays from the \gls{ue} antennas. Each ray that reaches a \gls{gnb} antenna after reflections, refractions, or diffraction gives a path with complex gain \mbox{$\alpha_p$}, which contains the attenuation and the phase shift due to propagation time \mbox{$\tau_p$}.
Modeled as plane waves, the \mbox{$P$} paths create the channel frequency response at subcarrier \mbox{$k$}
\begin{equation}
  \mathbf{h}_{k,t}=\bigl[H_{1,k,t},\ldots,H_{N,k,t}\bigr]^\mathrm{T}=\sum_{p=1}^{P} \alpha_p \, e^{-j2\pi k\Delta f \tau_p} \, \mathbf{a}(\theta_p).
  \label{eq:mpath}
\end{equation}
Since each pair of \gls{ue} and \gls{gnb} antennas is traced separately, the channel also contains the wavefront curvature neglected by~\eqref{eq:mpath}. However, this only matters within the Fraunhofer distance of the $3\lambda$ aperture, which is about \qty{1.6}{\metre} and is exceeded in all cases.

The channel impulse response for each \gls{ue}-\gls{gnb} antenna pair can be obtained by applying the \gls{idft} of $\widehat{\mathbf{H}}$ along the subcarrier dimension.
\begin{equation}
  \widehat{g}_{i,\ell,t}=\frac{1}{K_\mathrm{sc}}\sum_{k=0}^{K_\mathrm{sc}-1}\widehat{H}_{i,k,t}\,e^{\,j2\pi k\ell/K_\mathrm{sc}}.
  \label{eq:taps}
\end{equation}
Bin \mbox{$\ell$} represents delay \mbox{$\ell/(K_\mathrm{sc}\Delta f)\approx\ell/B$}, and paths with a delay difference smaller than \mbox{$1/B$} cannot be resolved with conventional estimators.

% !TEX root = <main.tex>
\section{Estimators and Analysis}
\label{sec:method}
\label{sec:methods}  
\label{sec:background}
\label{sec:estimators}
%==============================================================================
To use the sparse layouts with estimators for uniform linear arrays, we first calculate the covariance of their virtual \gls{ula}, the coarray covariance \mbox{$\mathbf{R}_v$}, which averages the entries of the sample covariance \mbox{$\mathbf{R}$} of \mbox{$\widehat{\mathbf{H}}$} with the same antenna spacing (Sec.~\ref{sec:coarray}). \Gls{bl} and \gls{fapbl} are applied to \mbox{$\mathbf{R}_v$} for the sparse arrays, and directly to \mbox{$\mathbf{R}$} for the \glspl{ula}.

%------------------------------------------------------------------------------
\subsection{Covariance and Difference Coarray}
\label{sec:coarray}
\label{sec:levers}
With \mbox{$\widehat{\mathbf{h}}_{k,t}$} the estimate of \mbox{$\mathbf{h}_{k,t}$} in~\eqref{eq:mpath}, the sample covariance matrix over all subcarriers and \gls{ue} antennas is computed as
\begin{equation}
  \mathbf{R}=\frac{1}{K_\mathrm{sc}N_\mathrm{tx}}\sum_{k=0}^{K_\mathrm{sc}-1}\sum_{t=1}^{N_\mathrm{tx}}\widehat{\mathbf{h}}_{k,t}\,\widehat{\mathbf{h}}_{k,t}^\mathrm{H}.
  \label{eq:cov}
\end{equation}
Each entry \mbox{$[\mathbf{R}]_{i,i'}$} belongs to an antenna pair \mbox{$(i,i')$} with the lag \mbox{$\xi = n_i-n_{i'}$}, the difference of the two antenna positions. The set of all lags forms the difference coarray~\cite{pal_nested}. For the \gls{mra} and the \gls{coa}, it contains every lag from 0 to \mbox{$N_v-1$} with \mbox{$N_v{=}7$} and \mbox{$N_v{=}5$}, respectively, creating a virtual \gls{ula} with \mbox{$N_v$} antennas. 
%To obtain the covariance \mbox{$\mathbf{R}_v$} of this virtual \gls{ula}, we average all entries of \mbox{$\mathbf{R}$} with the same lag $\xi$ into one value \mbox{$r_\xi$} and arrange these values as a Toeplitz matrix, \mbox{$[\mathbf{R}_v]_{m,m'}=r_{m-m'}$}.
To obtain the covariance \mbox{$\mathbf{R}_v$} of this virtual \gls{ula} coarray, we average all entries of \mbox{$\mathbf{R}$} with the same lag and arrange the averages as a Toeplitz matrix,
\begin{equation}
  r_\xi=\frac{1}{|\mathcal{S}_\xi|}\sum_{(i,i')\in\mathcal{S}_\xi}\mathbf{R}_{i,i'},\qquad [\mathbf{R}_{v}]_{m,m'}=r_{m-m'},
  \label{eq:coarray}
\end{equation}
where \mbox{$\mathcal{S}_\xi$} is the set of antenna pairs with lag \mbox{$\xi$} and \mbox{$m,m'=1,\ldots,N_v$}.

For the \gls{mra} \mbox{$|\mathcal{S}_\xi|=1$} for every lag \mbox{$\xi\neq0$}~\cite{moffet_mra}, for the \gls{coa} \mbox{$|\mathcal{S}_\xi|=2$} at \mbox{$|\xi|=1,2$}~\cite{vaidyanathan_coprime}, and for the \gls{ula}-7 up to \mbox{$|\mathcal{S}_\xi|=6$}.
If the paths are uncorrelated, \mbox{$\mathbf{R}_v$} equals the covariance of that same aperture \gls{ula}, so the \gls{mra} has the same \mbox{$\mathbf{R}_v$} as \gls{ula}-7 (Fig.~\ref{fig:beampatterns}, \mbox{$\rho=0$})~\cite{pal_nested,vaidyanathan_fund}. Each \mbox{$r_\xi$} then contains the value at lag \mbox{$\xi$} of the aperture-matched \gls{ula}.
Correlated paths add cross terms to \mbox{$\mathbf{R}$}, which can be reduced by averaging over the pairs with the same lag. Since \gls{mra} has no redundant lags, this is not possible here.

\subsection{Bartlett Beamforming (\glsentrytext{bl})}
\label{sec:bartlett}
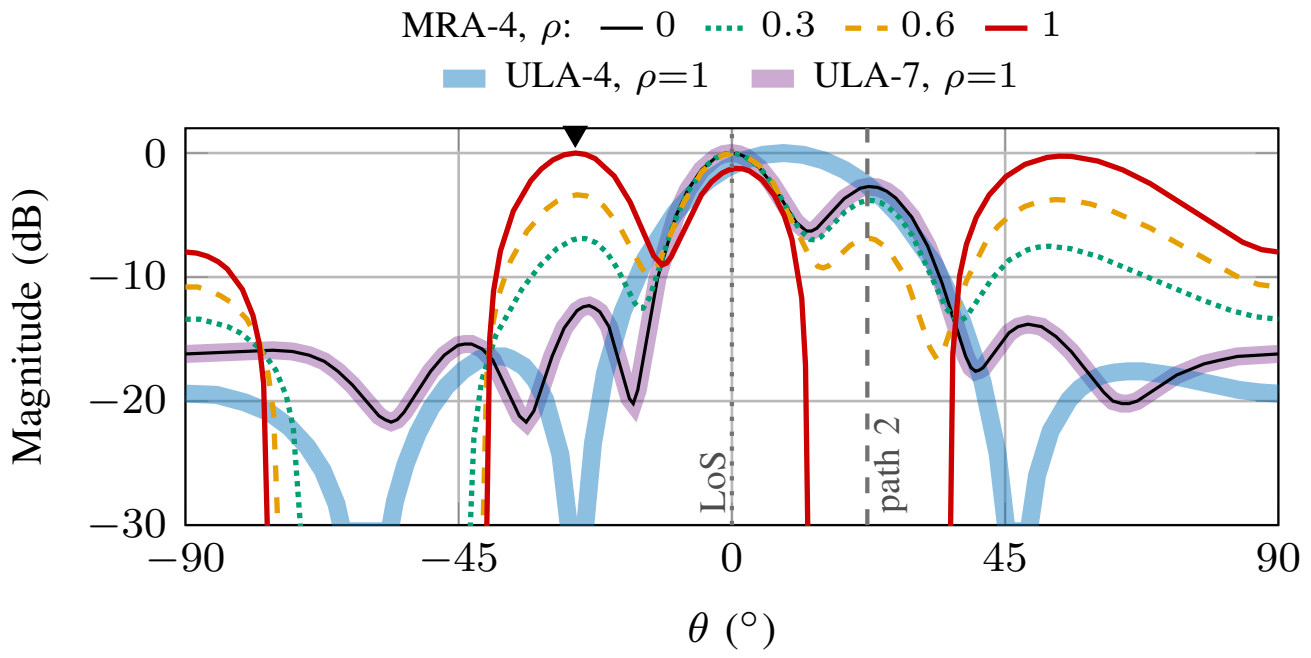
\begin{figure}[t]
\centering
\setlength\figureheight{0.30\columnwidth}
\setlength\figurewidth{0.383\columnwidth}
% Coherence sweep: MRA-4 on its coarray (rho = 0 drawn on top of ULA-7, the same curve) vs. ULA-4 and ULA-7
% Noiseless spectra, generated by scripts/make_fig2_coherence.py. Colors match the rest of the paper.
% \figurewidth is the width of one former panel, the axis spans two of them plus the gap.
\definecolor{mycolor1}{rgb}{0.00000,0.44700,0.74100}% ULA-4
\definecolor{mycolor2}{rgb}{0.85000,0.32500,0.09800}% MRA-4
\definecolor{mycolor3}{rgb}{0.18000,0.65000,0.35000}% COA-4
\definecolor{mycolor5}{rgb}{0.49400,0.18400,0.55600}% ULA-7
\definecolor{rho1}{rgb}{0.000,0.620,0.451}% coherence 0.3
\definecolor{rho2}{rgb}{0.902,0.624,0.000}% coherence 0.6
\definecolor{rho3}{rgb}{0.800,0.000,0.000}% coherence 1
\begin{tikzpicture}

\begin{axis}[%
wcncplot,
width={2\figurewidth+15pt},
height=\figureheight,
at={(0pt,0pt)},
ylabel={Magnitude (dB)},
xlabel={\mbox{$\theta$} (\mbox{$^\circ$})},
xmin=-90, xmax=90,
xtick={-90,-45,0,45,90},
ymin=-30, ymax=2,
]
\addplot [color=mycolor5, solid, line width=3.4pt, opacity=0.4, forget plot]
  table[row sep=crcr]{%
-90.00	-16.2\\
-75.62	-15.9\\
-72.38	-16\\
-69.62	-16.3\\
-67.12	-16.8\\
-64.88	-17.6\\
-62.50	-18.7\\
-58.12	-21.2\\
-57.12	-21.5\\
-56.12	-21.7\\
-55.12	-21.5\\
-54.00	-20.9\\
-49.62	-17.6\\
-47.38	-16.3\\
-45.12	-15.5\\
-44.00	-15.4\\
-42.88	-15.4\\
-41.12	-15.8\\
-39.38	-16.7\\
-35.00	-21.2\\
-33.88	-21.7\\
-32.62	-20.8\\
-29.62	-16.4\\
-27.62	-14.1\\
-25.50	-12.7\\
-24.50	-12.4\\
-23.50	-12.3\\
-22.62	-12.5\\
-21.75	-12.8\\
-20.25	-14\\
-16.88	-19.8\\
-16.25	-20.2\\
-15.50	-19.1\\
-12.25	-10.1\\
-9.25	-5.1\\
-7.25	-2.96\\
-5.00	-1.34\\
-2.62	-0.342\\
-1.38	-0.0841\\
-0.12	0\\
1.12	-0.0872\\
2.25	-0.312\\
4.50	-1.18\\
6.62	-2.5\\
10.50	-5.54\\
12.25	-6.29\\
13.12	-6.29\\
14.00	-6.06\\
18.50	-3.67\\
21.12	-2.84\\
22.50	-2.7\\
24.00	-2.77\\
25.50	-3.08\\
27.00	-3.63\\
29.62	-5.16\\
32.25	-7.52\\
34.62	-10.5\\
38.50	-16.4\\
39.38	-17.3\\
40.12	-17.6\\
40.75	-17.5\\
41.38	-17.3\\
45.62	-14.5\\
47.12	-14\\
48.75	-13.8\\
49.88	-13.9\\
51.00	-14\\
53.38	-14.8\\
55.88	-16\\
61.25	-19.3\\
62.75	-20\\
64.25	-20.2\\
65.38	-20.2\\
66.75	-20\\
73.25	-17.9\\
77.75	-17\\
80.38	-16.7\\
83.25	-16.4\\
90.00	-16.2\\
};
\addplot [color=mycolor1, solid, line width=3.4pt, opacity=0.45, forget plot]
  table[row sep=crcr]{%
-90.00	-19.4\\
-84.88	-19.5\\
-80.25	-20.1\\
-76.25	-20.9\\
-72.88	-22.1\\
-69.88	-23.7\\
-67.38	-25.6\\
-65.12	-28.3\\
-64.12	-30.5\\
nan	nan\\
-56.38	-30.5\\
-55.50	-28.1\\
-53.75	-25.1\\
-51.75	-22.6\\
-49.50	-20.5\\
-47.00	-18.8\\
-44.25	-17.5\\
-41.50	-16.6\\
-40.12	-16.4\\
-38.75	-16.4\\
-37.50	-16.4\\
-36.38	-16.6\\
-34.25	-17.2\\
-32.38	-18.3\\
-30.75	-19.9\\
-28.25	-24.3\\
-26.75	-30.5\\
nan	nan\\
-24.25	-30.5\\
-22.88	-23.4\\
-20.88	-17.7\\
-18.00	-12.8\\
-14.25	-8.52\\
-9.38	-4.84\\
-6.75	-3.41\\
-3.88	-2.18\\
-0.88	-1.22\\
2.12	-0.55\\
5.25	-0.138\\
8.50	0\\
11.75	-0.146\\
15.12	-0.594\\
18.50	-1.35\\
21.75	-2.37\\
24.88	-3.66\\
27.88	-5.2\\
33.38	-8.98\\
37.88	-13.5\\
41.25	-18.4\\
43.75	-24.2\\
45.25	-30.5\\
nan	nan\\
48.88	-30.5\\
50.25	-26\\
52.50	-22.4\\
55.50	-19.9\\
57.25	-19\\
59.25	-18.3\\
61.00	-17.9\\
63.00	-17.7\\
65.25	-17.6\\
67.62	-17.6\\
72.00	-17.9\\
83.50	-19.1\\
86.88	-19.3\\
90.00	-19.4\\
};
\addplot [color=black, solid, line width=0.6pt, forget plot]
  table[row sep=crcr]{%
-90.00	-16.2\\
-75.62	-15.9\\
-72.38	-16\\
-69.62	-16.3\\
-67.12	-16.8\\
-64.88	-17.6\\
-62.50	-18.7\\
-58.12	-21.2\\
-57.12	-21.5\\
-56.12	-21.7\\
-55.12	-21.5\\
-54.00	-20.9\\
-49.62	-17.6\\
-47.38	-16.3\\
-45.12	-15.5\\
-44.00	-15.4\\
-42.88	-15.4\\
-41.12	-15.8\\
-39.38	-16.7\\
-35.00	-21.2\\
-33.88	-21.7\\
-32.62	-20.8\\
-29.62	-16.4\\
-27.62	-14.1\\
-25.50	-12.7\\
-24.50	-12.4\\
-23.50	-12.3\\
-22.62	-12.5\\
-21.75	-12.8\\
-20.25	-14\\
-16.88	-19.8\\
-16.25	-20.2\\
-15.50	-19.1\\
-12.25	-10.1\\
-9.25	-5.1\\
-7.25	-2.96\\
-5.00	-1.34\\
-2.62	-0.342\\
-1.38	-0.0841\\
-0.12	0\\
1.12	-0.0872\\
2.25	-0.312\\
4.50	-1.18\\
6.62	-2.5\\
10.50	-5.54\\
12.25	-6.29\\
13.12	-6.29\\
14.00	-6.06\\
18.50	-3.67\\
21.12	-2.84\\
22.50	-2.7\\
24.00	-2.77\\
25.50	-3.08\\
27.00	-3.63\\
29.62	-5.16\\
32.25	-7.52\\
34.62	-10.5\\
38.50	-16.4\\
39.38	-17.3\\
40.12	-17.6\\
40.75	-17.5\\
41.38	-17.3\\
45.62	-14.5\\
47.12	-14\\
48.75	-13.8\\
49.88	-13.9\\
51.00	-14\\
53.38	-14.8\\
55.88	-16\\
61.25	-19.3\\
62.75	-20\\
64.25	-20.2\\
65.38	-20.2\\
66.75	-20\\
73.25	-17.9\\
77.75	-17\\
80.38	-16.7\\
83.25	-16.4\\
90.00	-16.2\\
};
\addplot [color=rho1, densely dotted, line width=1.0pt, forget plot]
  table[row sep=crcr]{%
-90.00	-13.4\\
-87.62	-13.4\\
-85.25	-13.7\\
-83.00	-14\\
-81.00	-14.5\\
-77.62	-15.8\\
-75.12	-17.5\\
-73.38	-19.6\\
-72.25	-22.1\\
-71.00	-30.5\\
nan	nan\\
-43.12	-30.5\\
-42.50	-23\\
-41.25	-18.4\\
-38.88	-14.7\\
-34.62	-11\\
-31.62	-9.08\\
-28.88	-7.73\\
-26.38	-7.02\\
-25.25	-6.89\\
-24.12	-6.9\\
-22.38	-7.23\\
-20.62	-8.01\\
-18.88	-9.3\\
-16.00	-12.1\\
-15.25	-12.5\\
-14.62	-12.5\\
-13.50	-11.6\\
-9.88	-6.04\\
-7.38	-3.2\\
-4.38	-1.08\\
-2.75	-0.418\\
-1.12	-0.0688\\
0.25	-0.0036\\
1.75	-0.169\\
4.50	-1.11\\
7.00	-2.7\\
11.12	-6.16\\
12.88	-6.97\\
13.75	-6.99\\
14.62	-6.77\\
18.62	-4.74\\
20.88	-4.01\\
22.12	-3.84\\
23.25	-3.84\\
24.50	-4\\
25.75	-4.35\\
27.75	-5.28\\
29.75	-6.68\\
35.25	-12.5\\
37.00	-13.5\\
37.75	-13.5\\
38.62	-13.2\\
42.88	-10.1\\
45.62	-8.64\\
48.75	-7.79\\
50.38	-7.59\\
52.25	-7.51\\
55.88	-7.72\\
60.50	-8.38\\
77.75	-11.9\\
82.25	-12.7\\
86.25	-13.2\\
90.00	-13.4\\
};
\addplot [color=rho2, dashed, line width=1.0pt, forget plot]
  table[row sep=crcr]{%
-90.00	-10.8\\
-88.00	-10.8\\
-86.12	-11.1\\
-84.25	-11.5\\
-82.62	-12\\
-79.88	-13.4\\
-77.75	-15.4\\
-76.38	-17.8\\
-75.50	-20.9\\
-74.75	-30.5\\
nan	nan\\
-41.00	-30.5\\
-40.38	-17.9\\
-39.62	-14.4\\
-38.50	-11.6\\
-36.50	-8.74\\
-33.75	-6.3\\
-30.50	-4.48\\
-28.75	-3.86\\
-27.12	-3.51\\
-25.50	-3.37\\
-24.00	-3.45\\
-22.50	-3.76\\
-21.12	-4.27\\
-18.62	-5.82\\
-14.88	-9.25\\
-14.12	-9.66\\
-13.50	-9.74\\
-12.12	-8.97\\
-8.00	-4.04\\
-5.00	-1.56\\
-3.25	-0.673\\
-1.50	-0.163\\
0.25	0\\
2.12	-0.199\\
4.50	-1.01\\
6.75	-2.38\\
12.50	-8.06\\
14.12	-9.13\\
15.00	-9.26\\
15.88	-9.11\\
19.50	-7.44\\
21.50	-6.92\\
22.62	-6.87\\
23.62	-6.99\\
25.62	-7.68\\
28.62	-10\\
32.62	-15.7\\
33.75	-16.6\\
34.25	-16.5\\
34.88	-15.9\\
38.62	-10.3\\
41.88	-7.13\\
43.75	-5.94\\
45.88	-4.99\\
48.25	-4.3\\
50.75	-3.9\\
53.25	-3.75\\
56.00	-3.82\\
59.00	-4.1\\
62.12	-4.57\\
68.88	-6.04\\
83.12	-9.93\\
86.75	-10.6\\
90.00	-10.8\\
};
\addplot [color=rho3, solid, line width=1.0pt, forget plot]
  table[row sep=crcr]{%
-90.00	-7.98\\
-88.12	-8.07\\
-86.38	-8.32\\
-84.62	-8.76\\
-83.12	-9.34\\
-80.62	-11\\
-78.88	-13.1\\
-77.88	-15.3\\
-77.12	-18.6\\
-76.50	-30.5\\
nan	nan\\
-40.38	-30.5\\
-39.88	-14.9\\
-39.25	-11.1\\
-38.12	-7.89\\
-36.00	-4.67\\
-33.12	-2.23\\
-31.38	-1.28\\
-29.50	-0.563\\
-27.62	-0.141\\
-25.75	0\\
-24.12	-0.111\\
-22.50	-0.455\\
-19.38	-1.86\\
-16.75	-3.97\\
-12.88	-8.29\\
-11.50	-9.02\\
-10.75	-8.87\\
-10.00	-8.36\\
-5.00	-3.35\\
-3.38	-2.33\\
-1.62	-1.62\\
-0.50	-1.36\\
0.62	-1.24\\
1.75	-1.27\\
2.88	-1.44\\
5.00	-2.17\\
7.00	-3.43\\
8.62	-5.05\\
9.88	-6.93\\
11.50	-11.7\\
12.12	-17.1\\
12.50	-30.5\\
nan	nan\\
36.00	-30.5\\
36.38	-16.2\\
37.50	-9.91\\
38.62	-7.36\\
40.25	-5.17\\
42.38	-3.37\\
45.12	-1.9\\
48.25	-0.916\\
51.88	-0.357\\
53.88	-0.252\\
55.88	-0.266\\
60.25	-0.645\\
64.38	-1.36\\
68.88	-2.46\\
84.12	-7.19\\
87.25	-7.79\\
90.00	-7.98\\
};
\addplot [color=black!55, dotted, line width=0.8pt, forget plot]
  coordinates {(0,-30) (0,2)};
\addplot [color=black!55, dashed, line width=0.8pt, forget plot]
  coordinates {(22.3,-30) (22.3,2)};
\addplot [only marks, mark=triangle*, mark size=2.4pt, mark options={rotate=180, fill=black, draw=black}, forget plot]
  coordinates {(-25.8,1.6)};
\node [font=\scriptsize, text=black!70, rotate=90, anchor=south west, inner sep=1pt] at (axis cs:0,-29.5) {LoS};
\node [font=\scriptsize, text=black!70, rotate=90, anchor=north west, inner sep=1pt] at (axis cs:22.3,-29.5) {path 2};
\end{axis}

\begin{axis}[%
hide axis, scale only axis, width=1pt, height=1pt, xmin=0, xmax=1, ymin=0, ymax=1,
at={({\figurewidth+0.5*15pt},{\figureheight+12.5pt})}, anchor=south west, legend columns=-1,
legend image code/.code={\draw[#1] (0cm,0cm) -- (0.28cm,0cm);},
legend style={at={(0,0)}, anchor=south, legend cell align=left, font=\scriptsize, draw=none, fill=none, inner sep=1pt, /tikz/every even column/.append style={column sep=3pt}},
]
\addlegendimage{empty legend}
\addlegendentry{MRA-4, $\rho$:}
\addlegendimage{color=black, solid, line width=0.6pt}
\addlegendentry{$0$}
\addlegendimage{color=rho1, densely dotted, line width=1.0pt}
\addlegendentry{$0.3$}
\addlegendimage{color=rho2, dashed, line width=1.0pt}
\addlegendentry{$0.6$}
\addlegendimage{color=rho3, solid, line width=1.0pt}
\addlegendentry{$1$}
\end{axis}
\begin{axis}[%
hide axis, scale only axis, width=1pt, height=1pt, xmin=0, xmax=1, ymin=0, ymax=1,
at={({\figurewidth+0.5*15pt},{\figureheight+3pt})}, anchor=south west, legend columns=-1,
legend image code/.code={\draw[#1] (0cm,0cm) -- (0.28cm,0cm);},
legend style={at={(0,0)}, anchor=south, legend cell align=left, font=\scriptsize, draw=none, fill=none, inner sep=1pt, /tikz/every even column/.append style={column sep=4pt}},
]
\addlegendimage{color=mycolor1, solid, line width=3.4pt, opacity=0.45}
\addlegendentry{ULA-4, $\rho{=}1$}
\addlegendimage{color=mycolor5, solid, line width=3.4pt, opacity=0.4}
\addlegendentry{ULA-7, $\rho{=}1$}
\end{axis}
\end{tikzpicture}%
\caption{Noiseless \gls{bl} spectra of a path at broadside and a second path, \qty{3}{\decibel} weaker at \ang{22.3}, in phase, with correlation coefficient \mbox{$\rho$}. At \mbox{$\rho=0$}, \gls{mra}-4 equals \gls{ula}-7. At \mbox{$\rho=1$}, it forms a spurious peak (\mbox{$\blacktriangledown$}).}
\label{fig:beampatterns}
\end{figure}

We apply \gls{bl}~\cite{krim_viberg} to the coarray covariance matrix \mbox{$\mathbf{R}_v$},
\begin{equation}
P(\theta)=\mathbf{a}_v(\theta)^\mathrm{H}\mathbf{R}_v\,\mathbf{a}_v(\theta),\qquad \hat\theta=\arg\max_\theta P(\theta),
  \label{eq:bartlett}
\end{equation}
where \mbox{$\mathbf{a}_v(\theta)$} is the steering vector~\eqref{eq:steer} of a \gls{ula} with \mbox{$N_v$} antennas (\mbox{$N_v=N$} for the \glspl{ula}).
For a single path or uncorrelated paths, \gls{bl} on \gls{mra}-4 results in the same spatial spectrum as \gls{ula}-7, with a mainlobe about half as wide as that of \gls{ula}-4. Fig.~\ref{fig:beampatterns} shows the noiseless spatial spectra for a \gls{los} path at broadside and a second path at \ang{22.3} with \qty{3}{\decibel} less power, for different values of the correlation coefficient \mbox{$\rho$}.
At \mbox{$\rho=0$} (fully uncorrelated, i.e., separable paths in the time domain), the spectrum of \gls{mra}-4 equals that of \gls{ula}-7.
With growing \mbox{$\rho$}, the cross terms appear in \mbox{$\mathbf{R}_v$}, such that at \mbox{$\rho=1$} a sidelobe of the \gls{mra}-4 spatial spectrum becomes a spurious peak, which exceeds the \gls{los} peak. \Gls{ula}-4 instead merges the peaks of both paths into one biased peak. A strong coherent in-bin path could thus cause a large error with \gls{mra}-4, but only a moderate bias with \gls{ula}-4.

%------------------------------------------------------------------------------

\begin{figure*}[t]
\centering
\setlength\figureheight{0.145\textwidth}
\includegraphics{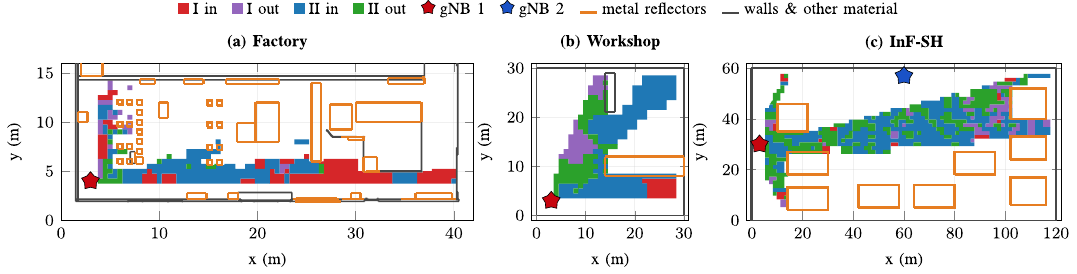}% Fig. 3 with labels as paths (EDAS gutter check); source: figures/map_regimes_halls_1x2.tex, regenerate with scripts/make_fig3_outlined.sh
\caption{Regime of each \gls{ue} position in the factory, workshop and InF-SH. \gls{gnb}~2 is used only in Sec.~\ref{sec:loc}.}
\label{fig:eval-maps}
\end{figure*}

%------------------------------------------------------------------------------
\subsection{First-Arrival-Path Bartlett Beamforming (\glsentrytext{fapbl})}
\label{sec:tdlos}

\Gls{fapbl} selects the \gls{los} bin in the time domain and removes all later paths before the angle scan, an established approach~\cite{Inserra2013,picocell_doa} that we use in its basic form.
\Gls{fapbl} sums the bin powers \mbox{$|\widehat{g}_{i,\ell,t}|^2$} of~\eqref{eq:taps} over all \gls{gnb} and \gls{ue} antennas and selects the earliest peak (position \mbox{$\ell_m$}) within \qty{10}{\decibel} of the strongest bin. With this threshold, it selects the \gls{los} bin on \qty{99}{\percent} of the links at \qty{10}{\decibel} \gls{snr}. 
From that bin it forms
\begin{equation}
  \mathbf{R}_m=\frac{1}{N_\mathrm{tx}}\sum_{t=1}^{N_\mathrm{tx}}\widehat{\mathbf{g}}_{\ell_m,t}\,\widehat{\mathbf{g}}_{\ell_m,t}^\mathrm{H},
  \label{eq:tapbf}
\end{equation}
where \mbox{$\widehat{\mathbf{g}}_{\ell,t}$} stacks \mbox{$\widehat{g}_{i,\ell,t}$} over the antennas, and applies~\eqref{eq:bartlett} to the coarray covariance~\eqref{eq:coarray} built from \mbox{$\mathbf{R}_m$}. \Gls{fapbl} thus differs from \gls{bl} only in that its covariance is calculated from the selected \gls{los} bin in the time domain.

Two mechanisms of \gls{fapbl} counteract each other. Its selected bin is a single snapshot per \gls{ue} antenna, so the subcarrier averaging of~\eqref{eq:cov} no longer decorrelates the paths, and those in \mbox{$\mathbf{R}_m$} are more strongly correlated than in \mbox{$\mathbf{R}$}. In turn, if the \gls{los} path is within \qty{10}{\decibel} of the strongest bin, \gls{fapbl} suppresses the paths outside the \gls{los} bin, so only the coherent in-bin paths remain.

Secs.~\ref{sec:coarray} to~\ref{sec:tdlos} lead to three predictions, which Sec.~\ref{sec:evaluation} tests. First, the aperture determines the error when the \gls{los} path dominates. Second, \gls{mra}-4, which has a single antenna pair per lag, is more susceptible than the other layouts to strong in-bin paths, because these stay coherent with the \gls{los} path. Third, \gls{fapbl} lowers the error most when the strongest \gls{nlos} path lies outside the \gls{los} bin.

\section{Evaluation}
\label{sec:results}
\label{sec:evaluation}
%==============================================================================

%------------------------------------------------------------------------------
\subsection{Setup and Link Regimes}
\label{sec:setup}
\label{sec:results-setup}
\label{sec:regimes}
We developed a 3GPP-compliant 5G \gls{nr} link-level simulator in MATLAB and Python and coupled it with the Sionna~RT ray tracer.
We simulate one \gls{ue} with \mbox{$N_\mathrm{tx}=2$} \gls{ue} antennas and one \gls{gnb} in band n78 (\mbox{$f_c=\qty{3.45}{\giga\hertz}$}, \mbox{$B=\qty{80}{\mega\hertz}$}, \mbox{$\Delta f=\qty{30}{\kilo\hertz}$}, \mbox{$K_\mathrm{sc}=2604$} subcarriers occupying \qty{78.1}{\mega\hertz}), so the \gls{los} bin spans \mbox{$1/B=\qty{12.5}{\nano\second}$} (\qty{3.75}{\metre}).  The \gls{srs} uses the configuration \mbox{$C_\mathrm{SRS}=51$}, \mbox{$B_\mathrm{SRS}=0$}~\cite{ts38211}, so it occupies 216 of the 217 resource blocks on every second subcarrier, and the channel at the other subcarriers is interpolated.

Sionna~RT~2.0.1~\cite{sionna_rt} traces the possible paths with up to five interactions (specular reflections, refractions, and at most one edge diffraction) from every \gls{ue} antenna (modeled omnidirectional) to every \gls{gnb} antenna (modeled as patch antennas after~\cite{tr38901}) of each layout by launching \mbox{$10^6$} rays per \gls{ue} antenna. 
From these paths, the simulator generates a multipath channel and passes a full time-domain uplink slot with the \gls{srs} in its last symbol through it.
We add \gls{awgn} to the received signal with a \gls{snr} of $10\,$dB, unless stated otherwise. The \gls{snr} is defined relative to the mean received power per antenna of the link.

The ray tracing is done for three indoor environments, with materials modeled according to~\cite{itur_p2040}:
\begin{itemize}
\item \textit{Factory}: a model of the OIC LIT Factory at JKU Linz~\cite{OIC_model}, an operational industrial hall with dense metallic machinery (orange in Fig.~\ref{fig:eval-maps}), studied in~\cite{johansson_pimrc2026}. The \gls{gnb} is located at \mbox{$(3,4,6)$}\,\unit{\metre} with its broadside at \ang{15} from the \mbox{$x$}-axis. The \gls{ue} positions are on a \qtyproduct{0.5 x 0.5}{\metre} grid at \qty{1.5}{\metre} height.
\item \textit{Workshop}: a \qtyproduct{30 x 30}{\metre} room with a metal table. The \gls{gnb} is at \mbox{$(3,3,4)$}\,\unit{\metre} with its broadside along the \mbox{$x$}-axis. The \gls{ue} positions are on a \qtyproduct{1 x 1}{\metre} grid at \qty{1}{\metre} height.
\item \textit{InF-SH} (indoor factory with sparse clutter): a \qtyproduct{120 x 60}{\metre} hall with a \qty{10}{\metre} ceiling, modeled after the 3GPP InF-SH scenario~\cite{tr38901}. The two \glspl{gnb} are located at \mbox{$(3,30,6)$}\,\unit{\metre} with broadside along the \mbox{$x$}-axis and at \mbox{$(60,57,6)$}\,\unit{\metre} with broadside at \ang{-90}, respectively. The \gls{ue} positions are on a \qtyproduct{1.5 x 1.5}{\metre} grid at \qty{2}{\metre} height. The second \gls{gnb} is only used for the localization example in Sec.~\ref{sec:results-loc2d}.
\end{itemize}

From the results of this simulator, we only consider those \mbox{$n=1373$} links for which the \glspl{ue} have geometric \gls{los} condition and are within the \gls{gnb} field of view (\mbox{$|\theta_\mathrm{LoS}|\le\ang{70}$}), as indicated by the colored areas in Fig.~\ref{fig:eval-maps}. Note that a link describes the transmission between a \gls{ue} position and the \gls{gnb} position, and is therefore independent of the antenna layout.

The three environments differ in their channel conditions (Table~\ref{tab:env-k-sir}). We pool their links to cover this range of conditions, and split them into regimes, motivated by the predictions of Sec.~\ref{sec:method}.
The first split considers the power of the \gls{los} path vs. the combined powers of the \gls{nlos} paths. For this, we use the Ricean \mbox{$K$}-factor \mbox{$K=10\log_{10}(|\alpha_\mathrm{LoS}|^2/\sum_{p\neq\mathrm{LoS}}|\alpha_p|^2)$}, with path powers averaged over all antennas of all layouts.
A link belongs to Regime~\textbf{I} for \mbox{$K<\qty{0}{\decibel}$}, or to Regime~\textbf{II} for \mbox{$K\geq\qty{0}{\decibel}$}. The second split differentiates between the cases where the strongest \gls{nlos} path lies either in the \gls{los} bin (``in'') or not (``out'').
Both labels are derived from the ray-traced ground truth, to which a real receiver does not have access.
\begin{table}[!t]
\centering
\caption{Description of the Environments}
\label{tab:env-k-sir}
\scriptsize
\setlength{\tabcolsep}{2.5pt}
\begin{tabular*}{\columnwidth}{@{\extracolsep{\fill}}lcccccc@{}}
\toprule
 & & Mean \mbox{$K$} & \multicolumn{4}{c}{Share of regime (\%)} \\
\cmidrule(lr){4-7}
Environment & \mbox{$n$} & (dB) & I in & I out & II in & II out \\
\midrule
\csname @@input\endcsname tables/env_regime_rows.tex % generated by scripts/make_results.py (env_regime_rows)
\bottomrule
\end{tabular*}
\end{table}
Table~\ref{tab:env-k-sir} lists the average \mbox{$K$}-factor for each environment and the regime split for the three environments, and Fig.~\ref{fig:eval-maps} shows the regime of each link.

%------------------------------------------------------------------------------
\subsection{Angle of Arrival Error Analysis}

We evaluate the distribution of the \gls{aoa} error over all links. For this, we define the error as \mbox{$|e|=|\hat\theta-\theta_\mathrm{LoS}|$} and describe it using its \gls{cdf}, its median, its \gls{P90}, and the proportion of links with ``large errors'', defined as errors \mbox{$|e|>\ang{15}$}. The \ang{15} threshold exceeds half the 3-dB beamwidth of \gls{bl} for every layout at broadside, which is \ang{7} to \ang{13}. Using the exact McNemar test, we compare two layouts or estimators on the same links, counting only those where one of the two has a large error. We consider a difference to be significant if its two-sided $p$-value is below $0.05$.

\begin{figure}[t]
\centering
\setlength\figureheight{0.30\columnwidth}
\setlength\figurewidth{0.82\columnwidth}
\input{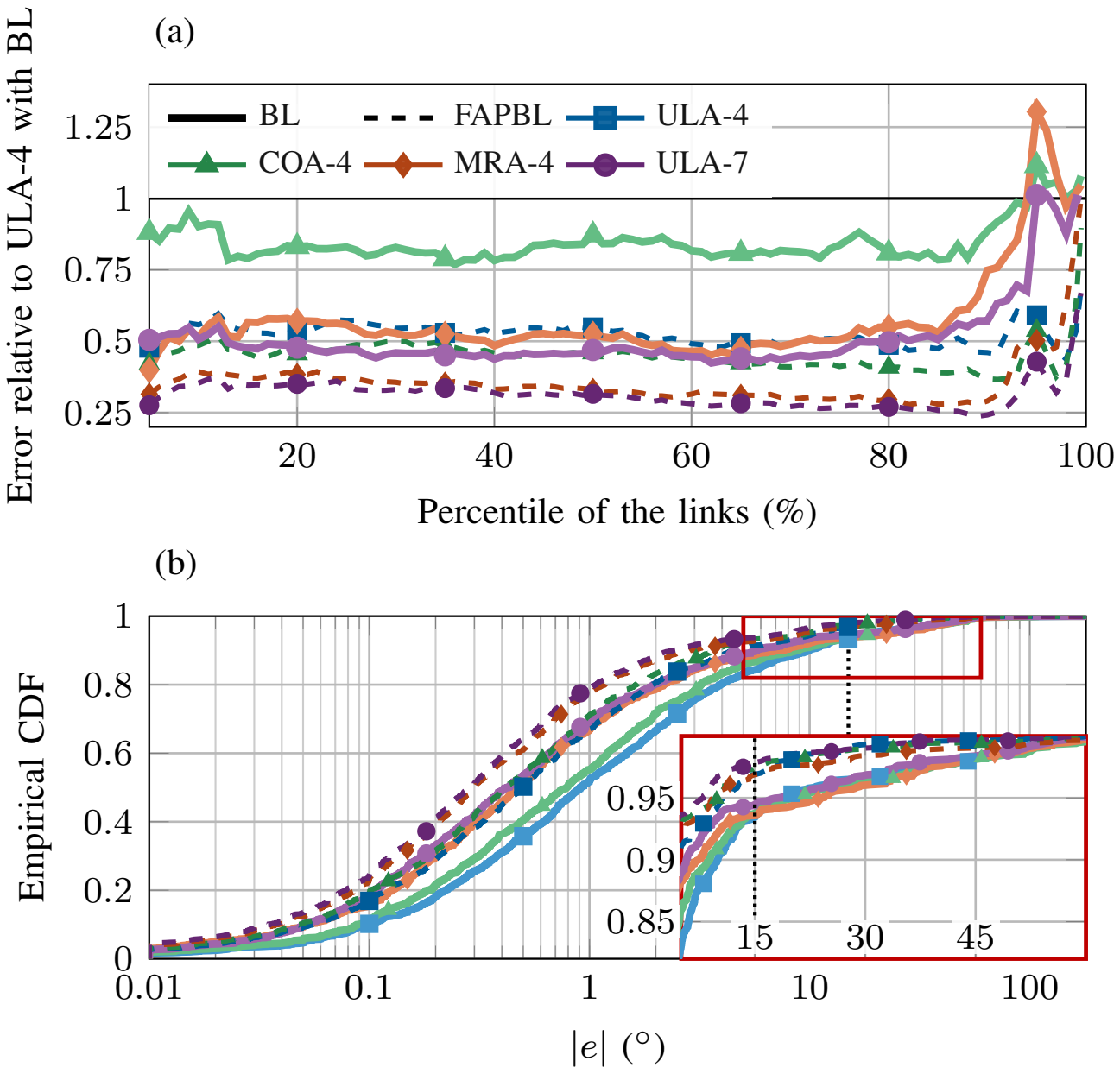}
\caption{Pooled \gls{aoa} error (\mbox{$n=1373$}, \qty{10}{\decibel} \gls{snr}). (a)~Error of each layout and estimator relative to \gls{ula}-4 with \gls{bl}, per percentile. Below 1: lower error. (b)~\gls{cdf}, inset: \ang{5} to \ang{60} on linear x axis.}
\label{fig:cdf-n4-algs}
\end{figure}

\begin{figure}[t]
\centering
\setlength\figureheight{0.30\columnwidth}
\setlength\figurewidth{0.86\columnwidth}
\input{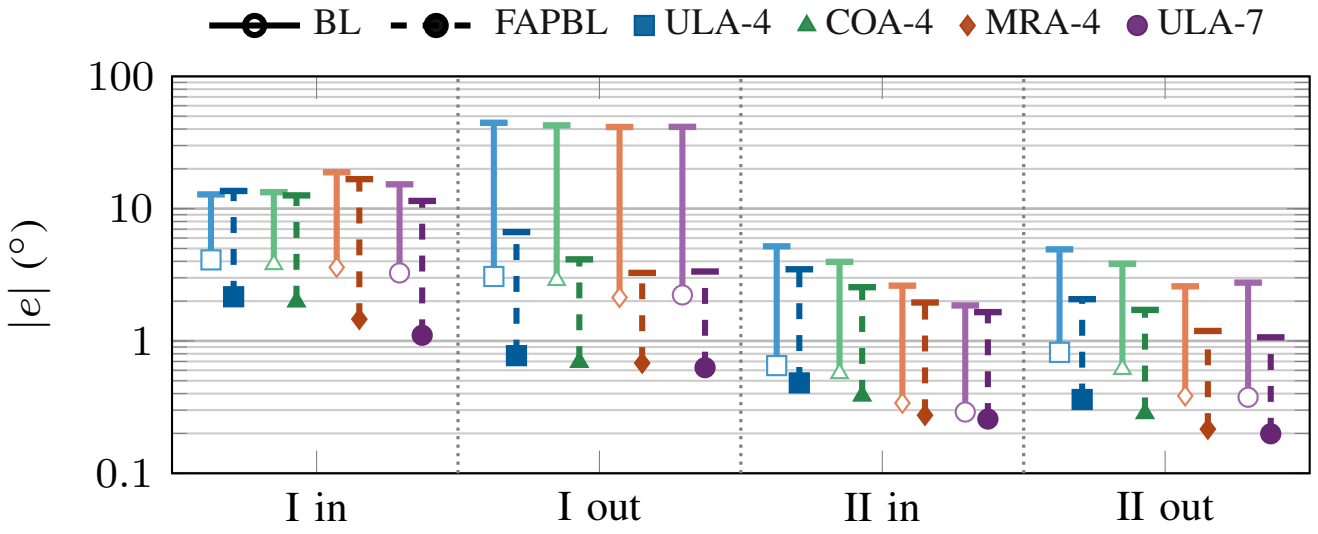}
\caption{Median (marker) and \gls{P90} (bar end) of the \gls{aoa} error per regime and antenna layout (\qty{10}{\decibel} \gls{snr}). Left, hollow: \gls{bl}. Right, filled: \gls{fapbl}.}
\label{fig:bar-regimes}
\end{figure}

Fig.~\ref{fig:cdf-n4-algs}(a) shows how the links of each layout and estimator are sorted by their error, and how the error at each percentile compares to that of \gls{ula}-4 with \gls{bl} at the same percentile. This shows three effects. First, up to the 94th percentile the error improvements can be attributed to the narrower mainlobe of the larger aperture. Here, \gls{coa}-4 and \gls{mra}-4 remain below \gls{ula}-4 with \gls{bl} (solid lines). \Gls{mra}-4 is close to \gls{ula}-7, which has twice the aperture of \gls{ula}-4 (\mbox{$3\lambda$} vs.\ \mbox{$1.5\lambda$}). Compared to \gls{ula}-4, \gls{mra}-4's median error is about half, and \gls{coa}-4, with \mbox{$2\lambda$}, lies in between. Most of these links lie in Regime~\textbf{II}, which holds \qty{80}{\percent} of all links. There the \gls{los} path dominates, so the errors remain within the mainlobe, which narrows as the aperture grows: \gls{mra}-4 has the lowest median and P90 of the \mbox{$N=4$} layouts with both estimators (Table~\ref{tab:regimes}, Fig.~\ref{fig:bar-regimes}).

\label{sec:results-n4}
\begin{table}[t]
\centering
\caption{\Gls{aoa} error, 2-D position error in InF-SH, and \gls{music} (last block), \qty{10}{\decibel} \gls{snr}. Bold: best \mbox{$N=4$} layout.}
\label{tab:regimes}
\label{tab:algs}
\scriptsize
\setlength{\tabcolsep}{0.8pt}
\begin{tabular*}{\columnwidth}{@{\extracolsep{\fill}}l@{\hspace{4pt}}lrrrrrrrr@{}}
\toprule
 & & \multicolumn{4}{c}{\gls{bl}} & \multicolumn{4}{c}{\gls{fapbl}} \\
\cmidrule(lr){3-6} \cmidrule(lr){7-10}
 & & \acrshort{ula}-4 & \acrshort{coa}-4 & \acrshort{mra}-4 & \textit{\acrshort{ula}-7}
 & \acrshort{ula}-4 & \acrshort{coa}-4 & \acrshort{mra}-4 & \textit{\acrshort{ula}-7} \\
\midrule
\csname @@input\endcsname tables/appendix/regime_rows_large.tex % generated by scripts/make_metrics_review.py
%\midrule
%\multicolumn{2}{@{}l}{Pooled, \mbox{$n=1373$}} & \multicolumn{4}{c}{Median ($^\circ$)} & \multicolumn{4}{c}{\acrshort{P90} ($^\circ$)} \\
%\cmidrule(lr){3-6} \cmidrule(lr){7-10}
%\csname @@input\endcsname tables/appendix/algs_rows_median.tex % generated by scripts/make_metrics_review.py
\bottomrule
\end{tabular*}
\end{table}

Second, \gls{fapbl} achieves a lower error for every layout at every percentile for the pooled data, since the \gls{nlos} paths outside the \gls{los} bin no longer distort the estimate. Towards the tail, the difference between \gls{fapbl} and \gls{bl} increases as the median \mbox{$K$}-factor drops from approximately \qty{5}{\decibel} for the links below the median error to approximately \qty{-1}{\decibel} for those above the 90th percentile. Regime~\textbf{I out} holds \qty{10}{\percent} of the links but about \qty{40}{\percent} of the large errors with \gls{bl}, and the estimator difference between the 85th and the 95th percentile of Fig.~\ref{fig:cdf-n4-algs}(a) can mostly be attributed to it. These have the largest \gls{bl} errors of all regimes, since most of them occur when the \gls{los} path arrives from a large angle (\mbox{$|\theta_\mathrm{LoS}|>\ang{40}$}), where the patch antenna pattern attenuates it. This means that an \gls{nlos} path from another direction can exceed it in power, independent of the antenna array layout. As the strongest \gls{nlos} path lies outside the \gls{los} bin in this regime, \gls{fapbl} removes most of these errors. This can also be seen in Fig.~\ref{fig:cdf-n4-algs}(b), which shows the \gls{cdf} of the pooled error. Within the inset, the curves can be split by the estimator, almost independently of the layout.

Third, for the largest errors the gain of \gls{fapbl} shrinks, because the errors that remain lie mostly on in-bin links (Regime~\textbf{I in}): a strong in-bin path stays coherent with the \gls{los} path and biases the \gls{los} peak, creates a spurious peak (Fig.~\ref{fig:beampatterns}), or locks on a \gls{nlos} path. In Regime~\textbf{I in}, \gls{fapbl} still halves the median error, but reduces the share of large errors much less (Table~\ref{tab:regimes}).

Over all links with \gls{bl}, neither \gls{coa}-4 nor \gls{mra}-4 differs significantly from \gls{ula}-4 in the share of large errors (\mbox{$p \geq 0.14$}), whereas \gls{ula}-7 has significantly fewer than both \gls{ula}-4 and \gls{mra}-4 (\mbox{$p < 0.023$}): the aperture gain of the \gls{mra} does not reach the tail. With \gls{fapbl}, the in-bin links retain most of the remaining large errors (\qtyrange{67}{81}{\percent}). On these links, \gls{mra}-4 with \gls{fapbl} has more large errors than the aperture-matched \gls{ula}-7 (\mbox{$p=0.001$}), whereas its difference from \gls{ula}-4 and \gls{coa}-4 is not significant (\mbox{$p=0.49$} and \mbox{$p=0.052$}). Against the smaller apertures, the mainlobe gain of the \gls{mra} and its sparsity penalty cancel; the comparison with \gls{ula}-7 isolates the penalty. Over all regimes, \gls{fapbl} lowers the number of large errors by \qtyrange{75}{84}{\percent} on the out-of-bin links, but only by \qtyrange{8}{37}{\percent} on the in-bin links.

\label{sec:results-regimes}

%------------------------------------------------------------------------------
\label{sec:results-envelope}
%\Gls{music}, the usual estimator in prior \gls{fr1} \gls{ul} \gls{aoa} work~\cite{ceresoli_aoa,single_anchor_aoa}, does not improve on these results (Table~\ref{tab:algs}): with \mbox{$n_s=1$}, it has a higher median and \gls{P90} than \gls{bl} for every layout, and even with \mbox{$n_s=2$} and the oracle peak selection, \gls{fapbl} has the lower median on every layout.

%------------------------------------------------------------------------------
\label{sec:results-snr}
To verify the robustness of these findings at low \gls{snr}, we repeat the evaluation for \gls{snr} values from \qtyrange{-30}{10}{\decibel}. From \qty{0}{\decibel} upwards, the median and the share of large errors change little. \Gls{fapbl} maintains its advantage over \gls{bl} down to \qty{-10}{\decibel}, but loses it at \qty{-20}{\decibel}, where it selects noise peaks before the \gls{los} bin. Initial measurements~\cite{johansson_pimrc2026} show \gls{snr} values above \qty{20}{\decibel} in the OIC LIT Factory, far above this limit.

Table~\ref{tab:algs} (last block) also lists results achieved with \gls{music}~\cite{schmidt_music}, used in prior work~\cite{ceresoli_aoa,single_anchor_aoa}, with spatial smoothing over subarrays that coherent paths require~\cite{pillai_kwon,pal_nested}. This reduces the aperture (\gls{mra}-4: \mbox{$3\lambda$} to \mbox{$2\lambda$}, \gls{coa}-4: \mbox{$2\lambda$} to \mbox{$1.5\lambda$}). With one assumed path (\mbox{$n_\mathrm{s}=1$}), its median and \gls{P90} exceed those of \gls{bl} on every layout. With \mbox{$n_\mathrm{s}=2$} and an oracle that selects the peak closest to the true \gls{los} angle, it exhibits fewer large errors than \gls{fapbl} on three layouts, but a higher median on every layout. We therefore do not consider it further.

%------------------------------------------------------------------------------
\subsection{Localization Error}
\label{sec:results-loc2d}
\label{sec:loc}
Localization is one of the main applications of uplink \gls{aoa} estimation in 5G \gls{nr}~\cite{5g_pos_tutorial}. To demonstrate the impact of \gls{aoa} errors on the localization error, we place a second \gls{gnb} with the same antenna layout in InF-SH (\gls{gnb}~2 in Fig.~\ref{fig:eval-maps}) and estimate the 513 \gls{ue} positions with geometric \gls{los} to both \glspl{gnb} from the two cone angles and  known \gls{ue} heights by iterative least squares. Position estimates outside the environment are mapped to its outer walls.

\begin{figure}[t]
\centering
\setlength\figureheight{0.25\columnwidth}
\setlength\figurewidth{0.80\columnwidth}
\input{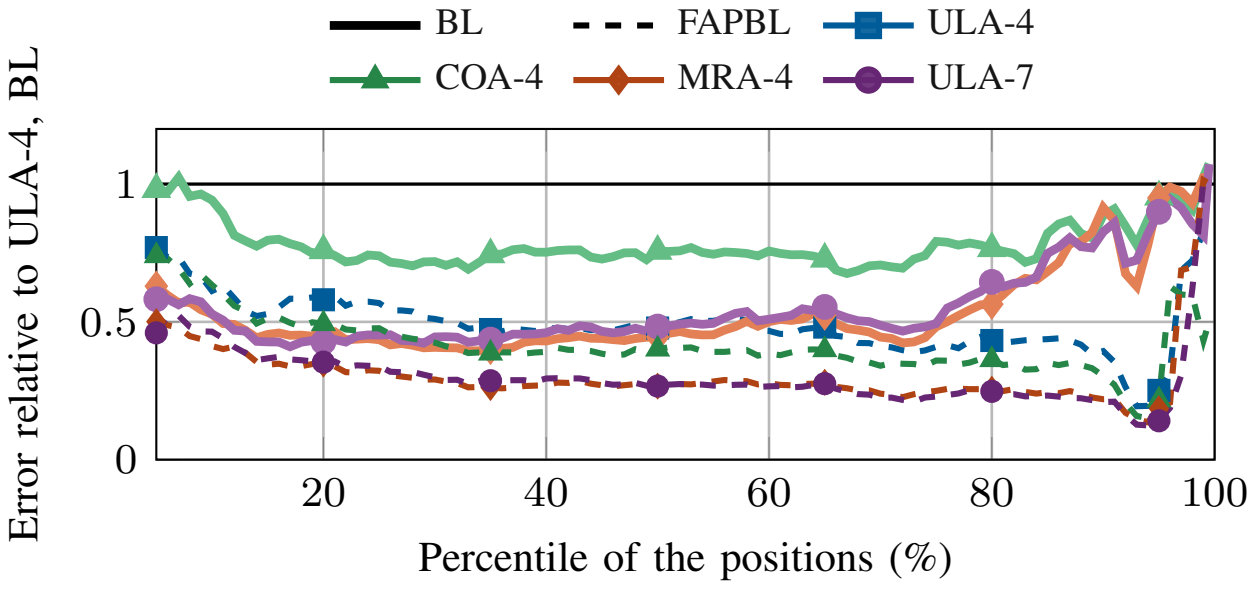}
\caption{2-D position error relative to \gls{ula}-4 with \gls{bl}, per percentile. Below 1: lower error.
}
\label{fig:loc2d-infsh}
\end{figure}

The position error follows the \gls{aoa} error (Fig.~\ref{fig:loc2d-infsh}, Table~\ref{tab:algs}): a larger aperture reduces the error at almost all positions and \gls{fapbl} leads to overall improvements. Consequently, \gls{mra}-4 with \gls{fapbl} has about one quarter of the median and \gls{P90} of \gls{ula}-4 with \gls{bl} and a little more than half of those of \gls{ula}-4 with \gls{fapbl}. Unlike the pooled \gls{aoa} error, \gls{mra}-4 reaches \gls{ula}-7 with both estimators, as \qty{95}{\percent} of these links are in Regime~\textbf{II}, where the aperture determines the error.
The tail also depends on the geometry. Near the line through both \glspl{gnb}, the two \gls{aoa} bearings are almost parallel, so small \gls{aoa} errors result in a large displacement of the estimate (high geometric dilution of precision). Therefore, the differences between the different layouts decrease above the 70th percentile with \gls{bl}. With \gls{fapbl}, the error relative to \gls{ula}-4 with \gls{bl} stays small and even decreases until the 96th percentile. Above this, an increasing number of estimates fall outside the hall and are mapped to its walls for all layouts, so all ratios rise toward 1 (Fig.~\ref{fig:loc2d-infsh}).

      % = evaluation.tex
% !TEX root = <main.tex>
% Replaces sec/limitations.tex and sec/conclusion.tex (limitations merged as the second paragraph).
\section{Conclusion}
\label{sec:conclusion}

We compared three four-antenna layouts for indoor \gls{fr1} uplink \gls{aoa} estimation on ray-traced 5G \gls{nr} \gls{srs} channel estimates from three different indoor environments, split the links into regimes, and translated the \gls{aoa} errors into position errors.
From the results, we draw the following conclusions:
First, the larger aperture of the \gls{mra} lowers the median error to a level close to that of a seven-antenna \gls{ula}, whereas the proportion of large errors is not changed significantly.
Second, selecting the \gls{los} bin in the time domain with \gls{fapbl} lowers the number of large errors for every layout if the strongest \gls{nlos} path lies outside the \gls{los} bin.
Third, paths within the \gls{los} bin continue to be the main source of large errors with \gls{fapbl}. On these links, the \gls{mra} has more large errors than the seven-antenna \gls{ula} of the same aperture, which is expected.
The position error of the two-site example follows the same pattern. Of the studied four-antenna layouts, the \gls{mra} in combination with \gls{fapbl} thus gives the lowest median \gls{aoa} and localization error.
Therefore, we expect that sparse antenna arrays will benefit industrial indoor positioning, possibly in combination with advanced estimators and tracking over several \gls{srs} occasions.
In our simulation study, phase noise, mutual coupling, and gain and phase mismatch between the receive chains are not modeled. We will address this with measurements in the OIC LIT Factory in future work.

   % includes the limitations; sec/limitations.tex is no longer used

\section*{Acknowledgment}
This work has been in part supported by the "University SAL Labs" initiative of Silicon Austria Labs (SAL) and its Austrian partner universities for applied fundamental research for electronic-based systems. It has also been supported by the COST Action CA22104-Behavioral Next Generation in Wireless Networks for Cyber Security (BEiNG-WISE).

\printbibliography

\newif\ifinternalappendix
\internalappendixfalse
\ifinternalappendix
\clearpage
\section*{Appendix: Unused Figures}
\setcounter{figure}{0}
\renewcommand{\thefigure}{A\arabic{figure}}
\setcounter{table}{0}
\renewcommand{\thetable}{A\arabic{table}}

\begin{figure}[!htb]
\centering
\setlength\figureheight{0.30\columnwidth}
\setlength\figurewidth{0.83\columnwidth}
\input{figures/appendix/loc_cdf_ratio}
\caption{2-D position error with two \glspl{gnb} in InF-SH (513 \gls{ue} positions, 10~dB \gls{snr}). (a)~\gls{cdf}. (b)~Error of each layout relative to \gls{ula}-4 with the same estimator, per percentile.}
\label{fig:draft-loc-cdf}
\end{figure}

\begin{figure}[!htb]
\centering
\setlength\figureheight{0.36\columnwidth}
\setlength\figurewidth{0.72\columnwidth}
\input{figures/appendix/loc_map}
\caption{2-D position error per \gls{ue} position in InF-SH (log color scale). Stars: \gls{gnb}~1 and \gls{gnb}~2. Dashed: line through both \glspl{gnb}.}
\label{fig:draft-loc-map}
\end{figure}

\begin{figure}[!htb]
\centering
\setlength\figureheight{0.33\columnwidth}
\setlength\figurewidth{0.6\columnwidth}
% Generated by scripts/make_metrics_review.py (internal appendix, percentiles of the per-link AoA error, n = 1420). Do not edit by hand.
\definecolor{colULAL}{rgb}{0.26000,0.59078,0.80834}
\definecolor{colULAD}{rgb}{0.00000,0.36207,0.60021}
\definecolor{colCOAL}{rgb}{0.39320,0.74100,0.51900}
\definecolor{colCOAD}{rgb}{0.14580,0.52650,0.28350}
\definecolor{colMRAL}{rgb}{0.88900,0.50050,0.33252}
\definecolor{colMRAD}{rgb}{0.68850,0.26325,0.07938}
\definecolor{colU7L}{rgb}{0.62556,0.39616,0.67144}
\definecolor{colU7D}{rgb}{0.40014,0.14904,0.45036}
\begin{tikzpicture}
\begin{axis}[
wcncplot, ymode=log, ymin=0.2, ymax=30, ytick={0.3,1,3,10,30}, yticklabels={0.3,1,3,10,30}, xmin=-0.6, xmax=2.6, xtick={0,1,2},
xticklabels={ULA-4, COA-4, MRA-4}, xmajorgrids=false, ylabel={Position error (m)}, title={},
legend style={at={(0.5,1.02)}, anchor=south, legend columns=2, legend cell align=left, align=left, font=\scriptsize, cells={anchor=west}, fill=white, fill opacity=0.92, draw=none},
]
\addlegendimage{only marks, black, mark=o, mark size=1.8pt}
\addlegendentry{\gls{bl}}
\addlegendimage{only marks, black, mark=*, mark size=1.8pt}
\addlegendentry{\gls{fapbl}}
\addplot[forget plot, color=colULAL, solid, line width=1.15pt] coordinates {(-0.15,1.361) (-0.15,11.1)};
\addplot[forget plot, only marks, color=colULAL, mark=square*, mark size=2pt, mark options={solid, colULAL, fill=white}] coordinates {(-0.15,1.361)};
\addplot[forget plot, only marks, color=colULAL, mark=-, mark size=3pt, mark options={solid, line width=1.2pt}] coordinates {(-0.15,11.1)};
\addplot[forget plot, color=colULAD, dashed, line width=1.15pt] coordinates {(0.15,0.6503) (0.15,4.376)};
\addplot[forget plot, only marks, color=colULAD, mark=square*, mark size=2pt, mark options={solid, colULAD, fill=colULAD}] coordinates {(0.15,0.6503)};
\addplot[forget plot, only marks, color=colULAD, mark=-, mark size=3pt, mark options={solid, line width=1.2pt}] coordinates {(0.15,4.376)};
\addplot[forget plot, color=colCOAL, solid, line width=1.15pt] coordinates {(0.85,1.03) (0.85,9.852)};
\addplot[forget plot, only marks, color=colCOAL, mark=triangle*, mark size=2pt, mark options={solid, colCOAL, fill=white}] coordinates {(0.85,1.03)};
\addplot[forget plot, only marks, color=colCOAL, mark=-, mark size=3pt, mark options={solid, line width=1.2pt}] coordinates {(0.85,9.852)};
\addplot[forget plot, color=colCOAD, dashed, line width=1.15pt] coordinates {(1.15,0.5455) (1.15,3.374)};
\addplot[forget plot, only marks, color=colCOAD, mark=triangle*, mark size=2pt, mark options={solid, colCOAD, fill=colCOAD}] coordinates {(1.15,0.5455)};
\addplot[forget plot, only marks, color=colCOAD, mark=-, mark size=3pt, mark options={solid, line width=1.2pt}] coordinates {(1.15,3.374)};
\addplot[forget plot, color=colMRAL, solid, line width=1.15pt] coordinates {(1.85,0.6053) (1.85,10.16)};
\addplot[forget plot, only marks, color=colMRAL, mark=diamond*, mark size=2pt, mark options={solid, colMRAL, fill=white}] coordinates {(1.85,0.6053)};
\addplot[forget plot, only marks, color=colMRAL, mark=-, mark size=3pt, mark options={solid, line width=1.2pt}] coordinates {(1.85,10.16)};
\addplot[forget plot, color=colMRAD, dashed, line width=1.15pt] coordinates {(2.15,0.3631) (2.15,2.435)};
\addplot[forget plot, only marks, color=colMRAD, mark=diamond*, mark size=2pt, mark options={solid, colMRAD, fill=colMRAD}] coordinates {(2.15,0.3631)};
\addplot[forget plot, only marks, color=colMRAD, mark=-, mark size=3pt, mark options={solid, line width=1.2pt}] coordinates {(2.15,2.435)};
\end{axis}
\end{tikzpicture}%
\caption{Median (marker) and \gls{P90} (bar end) of the 2-D position error per layout in InF-SH (513 \gls{ue} positions, 10~dB \gls{snr}).}
\label{fig:draft-loc-box}
\end{figure}

\begin{figure}[!htb]
\centering
\setlength\figureheight{0.36\columnwidth}
\setlength\figurewidth{0.88\columnwidth}
% Generated by scripts/make_metrics_review.py (internal appendix, percentiles of the per-link AoA error, n = 1420). Do not edit by hand.
\definecolor{colULAL}{rgb}{0.26000,0.59078,0.80834}
\definecolor{colULAD}{rgb}{0.00000,0.36207,0.60021}
\definecolor{colCOAL}{rgb}{0.39320,0.74100,0.51900}
\definecolor{colCOAD}{rgb}{0.14580,0.52650,0.28350}
\definecolor{colMRAL}{rgb}{0.88900,0.50050,0.33252}
\definecolor{colMRAD}{rgb}{0.68850,0.26325,0.07938}
\definecolor{colU7L}{rgb}{0.62556,0.39616,0.67144}
\definecolor{colU7D}{rgb}{0.40014,0.14904,0.45036}
\begin{tikzpicture}
\begin{groupplot}[
group style={group size=2 by 1, horizontal sep=1.25cm},
wcncplot, width=0.40\figurewidth, ymode=log, xmin=-0.6, xmax=2.6, xtick={0,1,2}, xticklabels={ULA-4, COA-4, MRA-4}, xmajorgrids=false, yminorgrids=false,
title style={font=\footnotesize, yshift=-0.6ex},
]
\nextgroupplot[title={(a) \gls{aoa} error at \gls{gnb}~1}, ymin=0.03, ymax=100, ytick={0.1,1,10,100}, ylabel={\mbox{$|e|$} (\mbox{$^\circ$})}]
\draw[color=colULAL, line width=0.8pt, fill=white] (axis cs:-0.36,0.214) rectangle (axis cs:-0.04,1.967);
\draw[color=colULAL, line width=0.8pt] (axis cs:-0.2,0.07851) -- (axis cs:-0.2,0.214) (axis cs:-0.2,1.967) -- (axis cs:-0.2,4.287);
\draw[color=colULAL, line width=1.4pt] (axis cs:-0.36,0.6356) -- (axis cs:-0.04,0.6356);
\addplot[forget plot, only marks, color=colULAL, mark=*, mark size=1.1pt] coordinates {(-0.2,7.447)};
\draw[color=colULAD, line width=0.8pt, fill=colULAD!35] (axis cs:0.04,0.1164) rectangle (axis cs:0.36,0.9122);
\draw[color=colULAD, line width=0.8pt] (axis cs:0.2,0.03965) -- (axis cs:0.2,0.1164) (axis cs:0.2,0.9122) -- (axis cs:0.2,2.254);
\draw[color=colULAD, line width=1.4pt] (axis cs:0.04,0.301) -- (axis cs:0.36,0.301);
\addplot[forget plot, only marks, color=colULAD, mark=*, mark size=1.1pt] coordinates {(0.2,3.933)};
\draw[color=colCOAL, line width=0.8pt, fill=white] (axis cs:0.64,0.1754) rectangle (axis cs:0.96,1.32);
\draw[color=colCOAL, line width=0.8pt] (axis cs:0.8,0.06421) -- (axis cs:0.8,0.1754) (axis cs:0.8,1.32) -- (axis cs:0.8,3.144);
\draw[color=colCOAL, line width=1.4pt] (axis cs:0.64,0.4737) -- (axis cs:0.96,0.4737);
\addplot[forget plot, only marks, color=colCOAL, mark=*, mark size=1.1pt] coordinates {(0.8,4.79)};
\draw[color=colCOAD, line width=0.8pt, fill=colCOAD!35] (axis cs:1.04,0.0979) rectangle (axis cs:1.36,0.8235);
\draw[color=colCOAD, line width=0.8pt] (axis cs:1.2,0.03351) -- (axis cs:1.2,0.0979) (axis cs:1.2,0.8235) -- (axis cs:1.2,1.737);
\draw[color=colCOAD, line width=1.4pt] (axis cs:1.04,0.2599) -- (axis cs:1.36,0.2599);
\addplot[forget plot, only marks, color=colCOAD, mark=*, mark size=1.1pt] coordinates {(1.2,3.242)};
\draw[color=colMRAL, line width=0.8pt, fill=white] (axis cs:1.64,0.1142) rectangle (axis cs:1.96,0.6376);
\draw[color=colMRAL, line width=0.8pt] (axis cs:1.8,0.02881) -- (axis cs:1.8,0.1142) (axis cs:1.8,0.6376) -- (axis cs:1.8,1.508);
\draw[color=colMRAL, line width=1.4pt] (axis cs:1.64,0.2655) -- (axis cs:1.96,0.2655);
\addplot[forget plot, only marks, color=colMRAL, mark=*, mark size=1.1pt] coordinates {(1.8,2.818)};
\draw[color=colMRAD, line width=0.8pt, fill=colMRAD!35] (axis cs:2.04,0.07688) rectangle (axis cs:2.36,0.444);
\draw[color=colMRAD, line width=0.8pt] (axis cs:2.2,0.02298) -- (axis cs:2.2,0.07688) (axis cs:2.2,0.444) -- (axis cs:2.2,1.118);
\draw[color=colMRAD, line width=1.4pt] (axis cs:2.04,0.1864) -- (axis cs:2.36,0.1864);
\addplot[forget plot, only marks, color=colMRAD, mark=*, mark size=1.1pt] coordinates {(2.2,1.784)};
\nextgroupplot[title={(b) Position error}, ymin=0.05, ymax=100, ytick={0.1,1,10,100}, ylabel={Error (m)}]
\draw[color=colULAL, line width=0.8pt, fill=white] (axis cs:-0.36,0.492) rectangle (axis cs:-0.04,3.892);
\draw[color=colULAL, line width=0.8pt] (axis cs:-0.2,0.1866) -- (axis cs:-0.2,0.492) (axis cs:-0.2,3.892) -- (axis cs:-0.2,11.1);
\draw[color=colULAL, line width=1.4pt] (axis cs:-0.36,1.361) -- (axis cs:-0.04,1.361);
\addplot[forget plot, only marks, color=colULAL, mark=*, mark size=1.1pt] coordinates {(-0.2,37.22)};
\draw[color=colULAD, line width=0.8pt, fill=colULAD!35] (axis cs:0.04,0.2795) rectangle (axis cs:0.36,1.593);
\draw[color=colULAD, line width=0.8pt] (axis cs:0.2,0.1142) -- (axis cs:0.2,0.2795) (axis cs:0.2,1.593) -- (axis cs:0.2,4.376);
\draw[color=colULAD, line width=1.4pt] (axis cs:0.04,0.6503) -- (axis cs:0.36,0.6503);
\addplot[forget plot, only marks, color=colULAD, mark=*, mark size=1.1pt] coordinates {(0.2,9.357)};
\draw[color=colCOAL, line width=0.8pt, fill=white] (axis cs:0.64,0.3639) rectangle (axis cs:0.96,3.083);
\draw[color=colCOAL, line width=0.8pt] (axis cs:0.8,0.1757) -- (axis cs:0.8,0.3639) (axis cs:0.8,3.083) -- (axis cs:0.8,9.852);
\draw[color=colCOAL, line width=1.4pt] (axis cs:0.64,1.03) -- (axis cs:0.96,1.03);
\addplot[forget plot, only marks, color=colCOAL, mark=*, mark size=1.1pt] coordinates {(0.8,35.49)};
\draw[color=colCOAD, line width=0.8pt, fill=colCOAD!35] (axis cs:1.04,0.2347) rectangle (axis cs:1.36,1.4);
\draw[color=colCOAD, line width=0.8pt] (axis cs:1.2,0.1183) -- (axis cs:1.2,0.2347) (axis cs:1.2,1.4) -- (axis cs:1.2,3.374);
\draw[color=colCOAD, line width=1.4pt] (axis cs:1.04,0.5455) -- (axis cs:1.36,0.5455);
\addplot[forget plot, only marks, color=colCOAD, mark=*, mark size=1.1pt] coordinates {(1.2,8.039)};
\draw[color=colMRAL, line width=0.8pt, fill=white] (axis cs:1.64,0.2141) rectangle (axis cs:1.96,1.877);
\draw[color=colMRAL, line width=0.8pt] (axis cs:1.8,0.09846) -- (axis cs:1.8,0.2141) (axis cs:1.8,1.877) -- (axis cs:1.8,10.16);
\draw[color=colMRAL, line width=1.4pt] (axis cs:1.64,0.6053) -- (axis cs:1.96,0.6053);
\addplot[forget plot, only marks, color=colMRAL, mark=*, mark size=1.1pt] coordinates {(1.8,35.36)};
\draw[color=colMRAD, line width=0.8pt, fill=colMRAD!35] (axis cs:2.04,0.1586) rectangle (axis cs:2.36,0.9718);
\draw[color=colMRAD, line width=0.8pt] (axis cs:2.2,0.07689) -- (axis cs:2.2,0.1586) (axis cs:2.2,0.9718) -- (axis cs:2.2,2.435);
\draw[color=colMRAD, line width=1.4pt] (axis cs:2.04,0.3631) -- (axis cs:2.36,0.3631);
\addplot[forget plot, only marks, color=colMRAD, mark=*, mark size=1.1pt] coordinates {(2.2,6.877)};
\end{groupplot}
\end{tikzpicture}%
\caption{Error distributions of the 513 localization positions in InF-SH (10~dB \gls{snr}): (a)~\gls{aoa} error at \gls{gnb}~1, (b)~2-D position error. Box: 25th to 75th percentile, bar: median, whiskers: 10th to 90th percentile, dot: 95th percentile. Light, hollow: \gls{bl}. Dark, filled: \gls{fapbl}.}
\label{fig:draft-loc-boxes}
\end{figure}

\begin{figure}[!htb]
\centering
\setlength\figureheight{0.30\columnwidth}
\setlength\figurewidth{0.80\columnwidth}
% Generated by scripts/make_metrics_review.py (internal appendix, percentiles of the per-link AoA error, n = 1420). Do not edit by hand.
\definecolor{colULAL}{rgb}{0.26000,0.59078,0.80834}
\definecolor{colULAD}{rgb}{0.00000,0.36207,0.60021}
\definecolor{colCOAL}{rgb}{0.39320,0.74100,0.51900}
\definecolor{colCOAD}{rgb}{0.14580,0.52650,0.28350}
\definecolor{colMRAL}{rgb}{0.88900,0.50050,0.33252}
\definecolor{colMRAD}{rgb}{0.68850,0.26325,0.07938}
\definecolor{colU7L}{rgb}{0.62556,0.39616,0.67144}
\definecolor{colU7D}{rgb}{0.40014,0.14904,0.45036}
\begin{tikzpicture}
\begin{groupplot}[
group style={group size=1 by 2, vertical sep=1.15cm},
wcncplot, xmin=5, xmax=100, ymin=-60, ymax=100, ytick={-50,0,50,100},
title style={font=\footnotesize, at={(0.02,0.97)}, anchor=north west, fill=white, inner sep=1pt},
]
\nextgroupplot[title={(a) AoA error}, ylabel={Improvement (\%)}, legend style={at={(0.02,0.03)}, anchor=south west, legend columns=1, legend cell align=left, align=left, font=\scriptsize, cells={anchor=west}, fill=white, fill opacity=0.92, draw=none}]
\addplot[forget plot, black, line width=0.6pt] coordinates {(5,0) (100,0)};
\addplot[color=colMRAD, solid, line width=1.15pt, mark=diamond*, mark size=1.6pt, mark repeat=15, mark options={solid, fill=colMRAD}]
  table[row sep=crcr]{%
5	60.1\\
6	53.43\\
7	48.51\\
8	50.05\\
9	45.78\\
10	48.54\\
11	44.32\\
12	41.68\\
13	48.32\\
14	48.54\\
15	43.3\\
16	43.43\\
17	42.14\\
18	42.2\\
19	42.03\\
20	42.98\\
21	42.89\\
22	43.03\\
23	43.8\\
24	43.75\\
25	44.11\\
26	45.88\\
27	47.6\\
28	47.95\\
29	46.62\\
30	47.18\\
31	48\\
32	47.92\\
33	46.98\\
34	45.69\\
35	47.54\\
36	48.23\\
37	49.02\\
38	49.39\\
39	49.65\\
40	51.57\\
41	50.31\\
42	49.34\\
43	48.57\\
44	47.48\\
45	47.29\\
46	47.79\\
47	47.28\\
48	47.84\\
49	48.08\\
50	47.52\\
51	48.49\\
52	48.93\\
53	47.45\\
54	49.33\\
55	50.79\\
56	51.43\\
57	51.1\\
58	53.25\\
59	53.49\\
60	53.6\\
61	53.35\\
62	54.77\\
63	53.65\\
64	54.27\\
65	52.79\\
66	51.11\\
67	50.75\\
68	50.93\\
69	51.77\\
70	51.05\\
71	50.08\\
72	49.07\\
73	49.84\\
74	49.75\\
75	49.4\\
76	48.36\\
77	45.31\\
78	47.01\\
79	45.11\\
80	45.01\\
81	44.43\\
82	43.83\\
83	45.11\\
84	45.27\\
85	47.1\\
86	43.18\\
87	39.4\\
88	38.87\\
89	34.62\\
90	25.16\\
91	24.22\\
92	19.29\\
93	14.72\\
94	1.005\\
95	-30.38\\
96	-23.93\\
97	-8.623\\
98	2.898\\
99	-1.876\\
99.5	-4.683\\
};
\addlegendentry{Aperture (\acrshort{mra}-4, \gls{bl})}
\addplot[color=colULAD, dashed, line width=1.15pt, mark=square*, mark size=1.6pt, mark repeat=15, mark options={solid, fill=colULAD}]
  table[row sep=crcr]{%
5	52.27\\
6	52.05\\
7	48.07\\
8	49.53\\
9	43.68\\
10	44.22\\
11	42.85\\
12	40.37\\
13	44.53\\
14	45.8\\
15	46.02\\
16	47.09\\
17	47.2\\
18	47.76\\
19	45.91\\
20	46.19\\
21	46.62\\
22	45.07\\
23	43.69\\
24	42.52\\
25	42.69\\
26	42.65\\
27	43.74\\
28	44.38\\
29	44.83\\
30	45.49\\
31	45.42\\
32	45.29\\
33	45.06\\
34	45.7\\
35	47.06\\
36	47.56\\
37	47.48\\
38	46.79\\
39	45.95\\
40	47.42\\
41	46.76\\
42	46.31\\
43	45.11\\
44	45.3\\
45	45.54\\
46	45.51\\
47	46.3\\
48	44.71\\
49	45.15\\
50	45.14\\
51	45.68\\
52	46.51\\
53	46.17\\
54	47.46\\
55	48\\
56	49.59\\
57	49.3\\
58	48.91\\
59	49.5\\
60	50.86\\
61	51.22\\
62	51.96\\
63	52.1\\
64	50.92\\
65	50.68\\
66	50.57\\
67	50.63\\
68	49.9\\
69	51.63\\
70	51.43\\
71	50.06\\
72	49.6\\
73	49.22\\
74	49.04\\
75	49.26\\
76	48.33\\
77	48.66\\
78	50.18\\
79	50.92\\
80	51.25\\
81	50.85\\
82	53.19\\
83	52.88\\
84	52.13\\
85	52.63\\
86	50.28\\
87	48.88\\
88	51\\
89	53.78\\
90	53.96\\
91	54.52\\
92	46.47\\
93	39.46\\
94	40.86\\
95	40.92\\
96	47.44\\
97	53.12\\
98	56.29\\
99	46.4\\
99.5	31.71\\
};
\addlegendentry{\Gls{fapbl} (\acrshort{ula}-4)}
\addplot[color=black, solid, line width=1.15pt, mark=*, mark size=1.6pt, mark repeat=15, mark options={solid, fill=black}]
  table[row sep=crcr]{%
5	68.48\\
6	66.03\\
7	64.52\\
8	63.27\\
9	61.35\\
10	60.65\\
11	61.59\\
12	60.75\\
13	61.71\\
14	62.16\\
15	62.83\\
16	62.92\\
17	62.28\\
18	61.78\\
19	60.83\\
20	61.64\\
21	61.72\\
22	60.64\\
23	62.3\\
24	63.22\\
25	62.91\\
26	63.08\\
27	63.88\\
28	64.64\\
29	64.13\\
30	64.36\\
31	64.92\\
32	64.62\\
33	64.75\\
34	63.99\\
35	64.66\\
36	64.13\\
37	64.52\\
38	64.7\\
39	65.55\\
40	66.84\\
41	66.72\\
42	66.41\\
43	65.8\\
44	65.8\\
45	65.47\\
46	65.86\\
47	66.47\\
48	66.29\\
49	66.56\\
50	66.87\\
51	67.91\\
52	67.67\\
53	67.51\\
54	67.74\\
55	68.23\\
56	69.12\\
57	69.13\\
58	69.5\\
59	69.07\\
60	68.52\\
61	67.6\\
62	68.45\\
63	68.58\\
64	68.72\\
65	68.93\\
66	68.92\\
67	69.01\\
68	68.62\\
69	69.62\\
70	70.22\\
71	70\\
72	69.63\\
73	70.21\\
74	70.34\\
75	70.11\\
76	69.91\\
77	69.27\\
78	70.33\\
79	70.73\\
80	70.34\\
81	70.61\\
82	72.24\\
83	71.65\\
84	71.28\\
85	72.05\\
86	71.98\\
87	71.75\\
88	71.24\\
89	72.04\\
90	70.95\\
91	68.77\\
92	64.15\\
93	52.44\\
94	49.34\\
95	49.71\\
96	53.94\\
97	52\\
98	37.01\\
99	13.51\\
99.5	0.198\\
};
\addlegendentry{Both (\acrshort{mra}-4, \gls{fapbl})}
\nextgroupplot[title={(b) Position error}, ylabel={Improvement (\%)}, xlabel={Percentile (\%)}]
\addplot[forget plot, black, line width=0.6pt] coordinates {(5,0) (100,0)};
\addplot[color=colMRAD, solid, line width=1.15pt, mark=diamond*, mark size=1.6pt, mark repeat=15, mark options={solid, fill=colMRAD}]
  table[row sep=crcr]{%
5	37.04\\
6	40.33\\
7	43.1\\
8	42.84\\
9	45.59\\
10	47.23\\
11	50.61\\
12	50.95\\
13	53.06\\
14	55.77\\
15	54.54\\
16	54.02\\
17	54.88\\
18	54.79\\
19	55.19\\
20	53.42\\
21	53.54\\
22	56.52\\
23	56.27\\
24	56.07\\
25	56.47\\
26	58.35\\
27	57.85\\
28	58.48\\
29	59.42\\
30	59.25\\
31	59.37\\
32	59.43\\
33	60.5\\
34	60.48\\
35	59.99\\
36	59.65\\
37	59.26\\
38	57.42\\
39	56.85\\
40	56.95\\
41	56.1\\
42	55.75\\
43	55.16\\
44	55.94\\
45	56.03\\
46	56.44\\
47	56.79\\
48	56.04\\
49	55.58\\
50	55.53\\
51	54.19\\
52	53.5\\
53	54.38\\
54	54.73\\
55	54.69\\
56	52.98\\
57	51.7\\
58	49.79\\
59	51.6\\
60	49.93\\
61	49.11\\
62	49.49\\
63	48.94\\
64	46.93\\
65	47.55\\
66	50.56\\
67	52.43\\
68	52.97\\
69	53.69\\
70	55.52\\
71	56\\
72	57.66\\
73	57.27\\
74	55.72\\
75	51.78\\
76	49.92\\
77	47.75\\
78	45.68\\
79	43.81\\
80	43.58\\
81	40.14\\
82	36.5\\
83	34.21\\
84	34.75\\
85	31.74\\
86	28.53\\
87	21.52\\
88	20.92\\
89	17.59\\
90	8.514\\
91	13.23\\
92	32.53\\
93	37.04\\
94	22.23\\
95	5.007\\
96	1.083\\
97	2.671\\
98	6.875\\
99	-2.445\\
99.5	-2.614\\
};
\addplot[color=colULAD, dashed, line width=1.15pt, mark=square*, mark size=1.6pt, mark repeat=15, mark options={solid, fill=colULAD}]
  table[row sep=crcr]{%
5	23.04\\
6	26.5\\
7	26.55\\
8	32.5\\
9	33.46\\
10	38.79\\
11	36.9\\
12	41.41\\
13	46.06\\
14	47.89\\
15	47.11\\
16	44.67\\
17	41.59\\
18	41.64\\
19	41.13\\
20	41.98\\
21	40.63\\
22	44.13\\
23	42.66\\
24	42.66\\
25	43.18\\
26	45.85\\
27	45.84\\
28	46.22\\
29	48.47\\
30	48.93\\
31	49.75\\
32	50.41\\
33	52.5\\
34	52.07\\
35	52.78\\
36	53.48\\
37	52.47\\
38	52.89\\
39	53.32\\
40	52.52\\
41	52.18\\
42	52.62\\
43	52.19\\
44	53\\
45	52.91\\
46	53.06\\
47	52.08\\
48	51.06\\
49	52.72\\
50	52.23\\
51	51.11\\
52	50.08\\
53	48.99\\
54	49.68\\
55	49.62\\
56	48.79\\
57	48.79\\
58	49.35\\
59	53.08\\
60	53.28\\
61	54.36\\
62	54.37\\
63	52.68\\
64	52.2\\
65	51.89\\
66	55.06\\
67	55.51\\
68	57.65\\
69	57.72\\
70	58.77\\
71	59.25\\
72	60.27\\
73	60.96\\
74	60.36\\
75	59.06\\
76	58.5\\
77	59.56\\
78	57.06\\
79	55.44\\
80	56.76\\
81	57.54\\
82	57.13\\
83	56.66\\
84	56.42\\
85	56.26\\
86	55.97\\
87	56.73\\
88	58.24\\
89	61.66\\
90	60.59\\
91	64.56\\
92	73.61\\
93	80.6\\
94	80.48\\
95	74.86\\
96	67.63\\
97	31.31\\
98	27.71\\
99	17.11\\
99.5	-0.1605\\
};
\addplot[color=black, solid, line width=1.15pt, mark=*, mark size=1.6pt, mark repeat=15, mark options={solid, fill=black}]
  table[row sep=crcr]{%
5	49.92\\
6	51.18\\
7	52.11\\
8	55.16\\
9	56.23\\
10	58.79\\
11	59.87\\
12	58.97\\
13	61.21\\
14	64.51\\
15	65.55\\
16	65.17\\
17	66.14\\
18	66.08\\
19	65.3\\
20	65.32\\
21	66.1\\
22	68.23\\
23	68.44\\
24	67.55\\
25	67.75\\
26	69.34\\
27	69.81\\
28	70.3\\
29	70.94\\
30	70.9\\
31	71.66\\
32	72.18\\
33	73.75\\
34	73.63\\
35	73.84\\
36	74.11\\
37	73.86\\
38	73.29\\
39	73.13\\
40	72.99\\
41	72.03\\
42	72.14\\
43	71.42\\
44	72.42\\
45	72.99\\
46	73.38\\
47	72.98\\
48	72.57\\
49	73.52\\
50	73.33\\
51	73.02\\
52	72.56\\
53	72.68\\
54	72.18\\
55	71.62\\
56	71.1\\
57	71.37\\
58	71.52\\
59	72.68\\
60	72.25\\
61	72.86\\
62	73.01\\
63	72.51\\
64	72.44\\
65	71.92\\
66	73.58\\
67	74.09\\
68	74.85\\
69	74.85\\
70	76.05\\
71	76.45\\
72	77.32\\
73	76.26\\
74	75.51\\
75	75.03\\
76	74.33\\
77	74.24\\
78	74.41\\
79	74.41\\
80	74.42\\
81	75.1\\
82	74.37\\
83	75.41\\
84	76.02\\
85	75.49\\
86	75.88\\
87	75.1\\
88	76.11\\
89	77.42\\
90	78.07\\
91	78.02\\
92	82.97\\
93	85.29\\
94	86.42\\
95	81.53\\
96	79.3\\
97	31.24\\
98	30.13\\
99	-1.448\\
99.5	-0.1605\\
};
\end{groupplot}
\end{tikzpicture}%
\caption{Improvement over \gls{ula}-4 with \gls{bl} per percentile (\mbox{$1-$} ratio of the percentiles): aperture alone, \gls{fapbl} alone, and both. (a)~\gls{aoa} error of all 1373 links, (b)~2-D position error of the 513 localization positions (10~dB \gls{snr}). Clipped at \mbox{$-60$}\,\%.}
\label{fig:draft-gain}
\end{figure}

\begin{figure}[!htb]
\centering
\setlength\figureheight{0.27\columnwidth}
\setlength\figurewidth{0.83\columnwidth}
\input{figures/appendix/sparse_beampatterns_stacked}
\caption{Former Fig.~2 (stacked panels). Noiseless Bartlett spectra. (a)~One path at broadside, with \gls{mra}-4 as plain Bartlett on its four antennas. (b)~A second path, 3~dB weaker at \mbox{$22.3^\circ$}, with zero relative phase and correlation coefficient \mbox{$\rho$}: the coarray spectrum of \gls{mra}-4 (``coarray'') forms a spurious peak (\mbox{$\blacktriangledown$}) that grows with \mbox{$\rho$}.}
\label{fig:draft-beampatterns-stacked}
\end{figure}

\begin{figure}[!htb]
\centering
\setlength\figureheight{0.33\columnwidth}
\setlength\figurewidth{0.85\columnwidth}
% Generated by scripts/make_metrics_review.py (internal appendix, percentiles of the per-link AoA error, n = 1420). Do not edit by hand.
\definecolor{colULAL}{rgb}{0.26000,0.59078,0.80834}
\definecolor{colULAD}{rgb}{0.00000,0.36207,0.60021}
\definecolor{colCOAL}{rgb}{0.39320,0.74100,0.51900}
\definecolor{colCOAD}{rgb}{0.14580,0.52650,0.28350}
\definecolor{colMRAL}{rgb}{0.88900,0.50050,0.33252}
\definecolor{colMRAD}{rgb}{0.68850,0.26325,0.07938}
\definecolor{colU7L}{rgb}{0.62556,0.39616,0.67144}
\definecolor{colU7D}{rgb}{0.40014,0.14904,0.45036}
\begin{tikzpicture}
\begin{groupplot}[
group style={group size=4 by 1, horizontal sep=0.16cm, yticklabels at=edge left},
wcncplot, width=0.235\figurewidth, ymode=log, ymin=0.15, ymax=6, ytick={0.2,0.5,1,2,5}, yticklabels={0.2,0.5,1,2,5},
xmode=log, xmin=0.5, xmax=45, xtick={1,3,10,30}, xticklabels={1,3,10,30}, title style={font=\footnotesize, yshift=-0.6ex},
]
\nextgroupplot[title={I in}, ylabel={Median \mbox{$|e|$} (\mbox{$^\circ$})}, legend style={at={(0,1.17)}, anchor=south west, legend columns=6, legend cell align=left, align=left, font=\scriptsize, cells={anchor=west}, fill=white, fill opacity=0.92, draw=none}]
\addlegendimage{only marks, black, mark=o, mark size=1.8pt}
\addlegendentry{BL}
\addlegendimage{only marks, black, mark=*, mark size=1.8pt}
\addlegendentry{FAPBL}
\addlegendimage{only marks, color=colULAD, mark=square*, mark size=1.8pt, mark options={solid, fill=colULAD}}
\addlegendentry{ULA-4}
\addlegendimage{only marks, color=colCOAD, mark=triangle*, mark size=1.8pt, mark options={solid, fill=colCOAD}}
\addlegendentry{COA-4}
\addlegendimage{only marks, color=colMRAD, mark=diamond*, mark size=1.8pt, mark options={solid, fill=colMRAD}}
\addlegendentry{MRA-4}
\addlegendimage{only marks, color=colU7D, mark=*, mark size=1.8pt, mark options={solid, fill=colU7D}}
\addlegendentry{ULA-7}
\draw[color=colULAD, line width=0.8pt, -{Stealth[length=3pt]}, shorten >=2pt, shorten <=2pt] (axis cs:8.03,4.1) -- (axis cs:7.3,2.158);
\addplot[forget plot, only marks, color=colULAL, mark=square*, mark size=1.7pt, mark options={solid, colULAL, fill=white}] coordinates {(8.03,4.1)};
\addplot[forget plot, only marks, color=colULAD, mark=square*, mark size=1.7pt, mark options={solid, fill=colULAD, colULAD}] coordinates {(7.3,2.158)};
\draw[color=colCOAD, line width=0.8pt, -{Stealth[length=3pt]}, shorten >=2pt, shorten <=2pt] (axis cs:8.76,3.794) -- (axis cs:5.11,1.981);
\addplot[forget plot, only marks, color=colCOAL, mark=triangle*, mark size=1.7pt, mark options={solid, colCOAL, fill=white}] coordinates {(8.76,3.794)};
\addplot[forget plot, only marks, color=colCOAD, mark=triangle*, mark size=1.7pt, mark options={solid, fill=colCOAD, colCOAD}] coordinates {(5.11,1.981)};
\draw[color=colMRAD, line width=0.8pt, -{Stealth[length=3pt]}, shorten >=2pt, shorten <=2pt] (axis cs:13.1,3.603) -- (axis cs:11.7,1.462);
\addplot[forget plot, only marks, color=colMRAL, mark=diamond*, mark size=1.7pt, mark options={solid, colMRAL, fill=white}] coordinates {(13.1,3.603)};
\addplot[forget plot, only marks, color=colMRAD, mark=diamond*, mark size=1.7pt, mark options={solid, fill=colMRAD, colMRAD}] coordinates {(11.7,1.462)};
\draw[color=colU7D, line width=0.8pt, -{Stealth[length=3pt]}, shorten >=2pt, shorten <=2pt] (axis cs:10.9,3.267) -- (axis cs:7.3,1.104);
\addplot[forget plot, only marks, color=colU7L, mark=*, mark size=1.7pt, mark options={solid, colU7L, fill=white}] coordinates {(10.9,3.267)};
\addplot[forget plot, only marks, color=colU7D, mark=*, mark size=1.7pt, mark options={solid, fill=colU7D, colU7D}] coordinates {(7.3,1.104)};
\nextgroupplot[title={I out}]
\draw[color=colULAD, line width=0.8pt, -{Stealth[length=3pt]}, shorten >=2pt, shorten <=2pt] (axis cs:27,3.073) -- (axis cs:4.26,0.7742);
\addplot[forget plot, only marks, color=colULAL, mark=square*, mark size=1.7pt, mark options={solid, colULAL, fill=white}] coordinates {(27,3.073)};
\addplot[forget plot, only marks, color=colULAD, mark=square*, mark size=1.7pt, mark options={solid, fill=colULAD, colULAD}] coordinates {(4.26,0.7742)};
\draw[color=colCOAD, line width=0.8pt, -{Stealth[length=3pt]}, shorten >=2pt, shorten <=2pt] (axis cs:23.4,2.881) -- (axis cs:4.96,0.6917);
\addplot[forget plot, only marks, color=colCOAL, mark=triangle*, mark size=1.7pt, mark options={solid, colCOAL, fill=white}] coordinates {(23.4,2.881)};
\addplot[forget plot, only marks, color=colCOAD, mark=triangle*, mark size=1.7pt, mark options={solid, fill=colCOAD, colCOAD}] coordinates {(4.96,0.6917)};
\draw[color=colMRAD, line width=0.8pt, -{Stealth[length=3pt]}, shorten >=2pt, shorten <=2pt] (axis cs:27.7,2.133) -- (axis cs:3.55,0.6808);
\addplot[forget plot, only marks, color=colMRAL, mark=diamond*, mark size=1.7pt, mark options={solid, colMRAL, fill=white}] coordinates {(27.7,2.133)};
\addplot[forget plot, only marks, color=colMRAD, mark=diamond*, mark size=1.7pt, mark options={solid, fill=colMRAD, colMRAD}] coordinates {(3.55,0.6808)};
\draw[color=colU7D, line width=0.8pt, -{Stealth[length=3pt]}, shorten >=2pt, shorten <=2pt] (axis cs:23.4,2.228) -- (axis cs:3.55,0.6284);
\addplot[forget plot, only marks, color=colU7L, mark=*, mark size=1.7pt, mark options={solid, colU7L, fill=white}] coordinates {(23.4,2.228)};
\addplot[forget plot, only marks, color=colU7D, mark=*, mark size=1.7pt, mark options={solid, fill=colU7D, colU7D}] coordinates {(3.55,0.6284)};
\nextgroupplot[title={II in}]
\draw[color=colULAD, line width=0.8pt, -{Stealth[length=3pt]}, shorten >=2pt, shorten <=2pt] (axis cs:3.76,0.6511) -- (axis cs:2.78,0.4819);
\addplot[forget plot, only marks, color=colULAL, mark=square*, mark size=1.7pt, mark options={solid, colULAL, fill=white}] coordinates {(3.76,0.6511)};
\addplot[forget plot, only marks, color=colULAD, mark=square*, mark size=1.7pt, mark options={solid, fill=colULAD, colULAD}] coordinates {(2.78,0.4819)};
\draw[color=colCOAD, line width=0.8pt, -{Stealth[length=3pt]}, shorten >=2pt, shorten <=2pt] (axis cs:3.62,0.5691) -- (axis cs:2.36,0.3849);
\addplot[forget plot, only marks, color=colCOAL, mark=triangle*, mark size=1.7pt, mark options={solid, colCOAL, fill=white}] coordinates {(3.62,0.5691)};
\addplot[forget plot, only marks, color=colCOAD, mark=triangle*, mark size=1.7pt, mark options={solid, fill=colCOAD, colCOAD}] coordinates {(2.36,0.3849)};
\draw[color=colMRAD, line width=0.8pt, -{Stealth[length=3pt]}, shorten >=2pt, shorten <=2pt] (axis cs:2.78,0.3394) -- (axis cs:2.64,0.2745);
\addplot[forget plot, only marks, color=colMRAL, mark=diamond*, mark size=1.7pt, mark options={solid, colMRAL, fill=white}] coordinates {(2.78,0.3394)};
\addplot[forget plot, only marks, color=colMRAD, mark=diamond*, mark size=1.7pt, mark options={solid, fill=colMRAD, colMRAD}] coordinates {(2.64,0.2745)};
\draw[color=colU7D, line width=0.8pt, -{Stealth[length=3pt]}, shorten >=2pt, shorten <=2pt] (axis cs:2.23,0.2903) -- (axis cs:1.53,0.2569);
\addplot[forget plot, only marks, color=colU7L, mark=*, mark size=1.7pt, mark options={solid, colU7L, fill=white}] coordinates {(2.23,0.2903)};
\addplot[forget plot, only marks, color=colU7D, mark=*, mark size=1.7pt, mark options={solid, fill=colU7D, colU7D}] coordinates {(1.53,0.2569)};
\nextgroupplot[title={II out}]
\draw[color=colULAD, line width=0.8pt, -{Stealth[length=3pt]}, shorten >=2pt, shorten <=2pt] (axis cs:3.99,0.8201) -- (axis cs:1.86,0.3609);
\addplot[forget plot, only marks, color=colULAL, mark=square*, mark size=1.7pt, mark options={solid, colULAL, fill=white}] coordinates {(3.99,0.8201)};
\addplot[forget plot, only marks, color=colULAD, mark=square*, mark size=1.7pt, mark options={solid, fill=colULAD, colULAD}] coordinates {(1.86,0.3609)};
\draw[color=colCOAD, line width=0.8pt, -{Stealth[length=3pt]}, shorten >=2pt, shorten <=2pt] (axis cs:3.99,0.612) -- (axis cs:1.33,0.2835);
\addplot[forget plot, only marks, color=colCOAL, mark=triangle*, mark size=1.7pt, mark options={solid, colCOAL, fill=white}] coordinates {(3.99,0.612)};
\addplot[forget plot, only marks, color=colCOAD, mark=triangle*, mark size=1.7pt, mark options={solid, fill=colCOAD, colCOAD}] coordinates {(1.33,0.2835)};
\draw[color=colMRAD, line width=0.8pt, -{Stealth[length=3pt]}, shorten >=2pt, shorten <=2pt] (axis cs:3.19,0.3846) -- (axis cs:0.798,0.2158);
\addplot[forget plot, only marks, color=colMRAL, mark=diamond*, mark size=1.7pt, mark options={solid, colMRAL, fill=white}] coordinates {(3.19,0.3846)};
\addplot[forget plot, only marks, color=colMRAD, mark=diamond*, mark size=1.7pt, mark options={solid, fill=colMRAD, colMRAD}] coordinates {(0.798,0.2158)};
\draw[color=colU7D, line width=0.8pt, -{Stealth[length=3pt]}, shorten >=2pt, shorten <=2pt] (axis cs:3.46,0.3755) -- (axis cs:1.06,0.1989);
\addplot[forget plot, only marks, color=colU7L, mark=*, mark size=1.7pt, mark options={solid, colU7L, fill=white}] coordinates {(3.46,0.3755)};
\addplot[forget plot, only marks, color=colU7D, mark=*, mark size=1.7pt, mark options={solid, fill=colU7D, colU7D}] coordinates {(1.06,0.1989)};
\end{groupplot}
\path (group c1r1.south west) -- (group c4r1.south east) node[midway, below=4.2mm, font=\footnotesize] {Share of large errors, \mbox{$|e|>15^\circ$} (\%)};
\end{tikzpicture}%
\caption{Former Fig.~5. Median and share of large errors per regime and layout (10~dB \gls{snr}). Hollow: \gls{bl}, filled: \gls{fapbl}, arrow: change from \gls{bl} to \gls{fapbl}.}
\label{fig:draft-bar-regimes}
\end{figure}

\fi

\end{document}